%% file: main.tex
\PassOptionsToPackage{dvipsnames,svgnames}{xcolor}
\documentclass[sigconf, nonacm]{acmart}

\input{macros}

\begin{document}

\title{ColPiPNN: Lifting Partition-Based Graph Construction for Scalable Multi-Vector Retrieval}

\author{Kishen N Gowda}
\affiliation{%
  \institution{University of Maryland}
  \city{College Park}
  \state{Maryland}
  \country{USA}
}
\email{kishen19@umd.edu}

\author{Laxman Dhulipala}
\affiliation{%
  \institution{University of Maryland}
  \city{College Park}
  \state{Maryland}
  \country{USA}
}
\email{laxman@umd.edu}

\author{Lars Gottesb{\"u}ren}
\affiliation{%
  \institution{Google Research}
  \city{Z{\"u}rich}
  \country{Switzerland}
}
\email{gottesbueren@google.com}

\author{Rajesh Jayaram}
\affiliation{%
  \institution{Google Research}
  \city{New York City}
  \state{New York}
  \country{USA}
}
\email{rkjayaram@google.com}

\author{Tobias Rubel}
\affiliation{%
  \institution{University of Maryland}
  \city{College Park}
  \state{Maryland}
  \country{USA}
}
\email{trubel@umd.edu}

\author{Richard Wen}
\affiliation{%
  \institution{University of Maryland}
  \city{College Park}
  \state{Maryland}
  \country{USA}
}
\email{rwen@umd.edu}

\begin{abstract}
Multi-vector models such as ColBERT represent queries and documents as sets of token vectors, scored by the Chamfer similarity, and achieve excellent accuracy on retrieval tasks.
Existing multi-vector retrieval systems like PLAID and WARP rely on token-level inverted indexes (IVF).
In single-vector search, by contrast, proximity graphs are the standard because they reach high recall while comparing far fewer candidates than IVF.
Fewer comparisons matter even more under Chamfer similarity, which scores thousands of token pairs per comparison.
However, building a search graph on multi-vectors with methods like Vamana is very slow due to insertions searching the partial graph using costly Chamfer comparisons.
Similarly, at query time, although graphs score far fewer documents than IVF, scoring with Chamfer still makes naive graph search slow.

We present \colpipnn, a native multi-vector graph index.
To build the graph without document-level search, \colpipnn extends \pipnn by partitioning all token embeddings into overlapping leaves, aggregating (lifting) within-leaf matches into a candidate shortlist per document, and pruning each shortlist with full-token Chamfer scores.
At query time, it navigates on 1-bit codes of token-pooled documents with a coarse summary filter and reranks only the final candidates with high-precision Chamfer similarity.

We evaluate \colpipnn on 12 datasets against eight baseline methods. 
To isolate our algorithmic contribution, we re-engineered the baselines, averaging over 17$\times$ faster builds and 13$\times$ faster queries across optimized methods.
Against these strengthened baselines, which exceed the current state-of-the-art, \colpipnn still builds 2.2$\times$ faster than the fastest competitor on average and achieves 4.5$\times$ higher query throughput at 90\% recall.
On MS MARCO v2 (7.95 billion tokens), which no unmodified baseline can index within our memory and 12-hour limits, \colpipnn builds in just 18.6 minutes on one machine and serves 7,500 queries per second at 90\% recall.
\colpipnn shows that native proximity graphs are a scalable foundation for billion-token multi-vector retrieval.

\end{abstract}

\maketitle

\pagestyle{plain}

\input{1_intro}

\input{2_background}

\input{3_colpipnn}

\input{4_implementation}

\input{5_experiments}

\input{6_related}

\input{7_conclusion}

\bibliographystyle{ACM-Reference-Format}
\bibliography{references}

\appendix
\input{appendix}

\end{document}

%% file: macros.tex
\usepackage[utf8]{inputenc}
\usepackage[T1]{fontenc}

\usepackage{amsmath}
\usepackage{amsthm}
\usepackage{amsfonts}
\usepackage{booktabs}
\usepackage{multirow}
\usepackage{adjustbox}
\usepackage{rotating}
\usepackage{enumitem}
\usepackage{subcaption}
\usepackage[linesnumbered, ruled, vlined]{algorithm2e}
\DontPrintSemicolon
\SetKwInput{Input}{Input}
\SetKwInput{Output}{Output}
\SetKwProg{function}{Function}{:}{}
\SetKwProg{parfor}{parallel for}{\:do}{}

\SetVlineSkip{0.2pt}        %
\SetInd{0.7em}{0.7em}     %

\usepackage{graphicx}
\usepackage{tikz}
\usetikzlibrary{arrows.meta,decorations.pathreplacing}
\usepackage{enumitem}
\usepackage{textgreek}
\usepackage{tabularx}
\usepackage{xspace}
\usepackage[capitalise]{cleveref}
\usepackage{colortbl}
\definecolor{hmBest}{HTML}{A7DFB9}
\definecolor{hmLow}{HTML}{EDF6D6}
\definecolor{hmMid}{HTML}{FDE3A7}
\definecolor{hmHigh}{HTML}{F8B894}
\definecolor{hmSev}{HTML}{EB8E82}
\usepackage{tcolorbox}

\newtheorem{definition}{Definition}

\makeatletter
\newcommand{\multiline}[1]{%
  \begin{tabularx}{\dimexpr\linewidth-\ALG@thistlm}[t]{@{}X@{}}
    #1
  \end{tabularx}
}
\makeatother



\def \cP {\mathcal{P}\xspace}

\newcommand{\R}{\ensuremath{\mathbb{R}}}

\newcommand{\myparagraph}[1]{\vspace{.05in}\noindent {\bf #1.}}

\newcommand{\colpipnn}{\textsc{ColPiPNN}\xspace}
\newcommand{\method}{\colpipnn}

\newcommand{\robustprune}{\textsc{RobustPrune}\xspace}
\newcommand{\pipnn}{\textsc{PiPNN}\xspace}
\newcommand{\xtr}{\textsc{XTR}\xspace}
\newcommand{\muvera}{\textsc{MUVERA}\xspace}

\newcommand{\mvivf}{\textrm{MV-IVF}\xspace}
\newcommand{\mvvamana}{\textrm{MV-Vamana}\xspace}
\newcommand{\mvsic}{\textrm{MVSIC}\xspace}
\newcommand{\mvvamanap}{\textrm{MV-Vamana+}\xspace}
\newcommand{\muverap}{\textsc{MUVERA}+\xspace}
\newcommand{\svh}{\textrm{SVH}\xspace}
\newcommand{\svhp}{\textrm{SVH+}\xspace}  %
\newcommand{\mvivfp}{\textrm{MV-IVF+}\xspace}  %
\newcommand{\gemp}{GEM+\xspace}  %

\newcommand{\maxsim}{\ensuremath{\mathrm{MaxSim}}\xspace}

\newcommand{\chamfer}{\ensuremath{\mathrm{Chamfer}}\xspace}
\newcommand{\estchamfer}{\ensuremath{\widehat{\mathrm{Chamfer}}}\xspace}

\DeclareRobustCommand{\appref}[1]{\ref{#1}}

%% file: 1_intro.tex
\section{Introduction}\label{sec:intro}

Multi-vector embeddings are widely used in modern retrieval, from web passage search to visual document retrieval.
Models such as ColBERT~\cite{khattab2020colbert,santhanam2022colbertv2} and ColPali~\cite{faysse2025colpali} represent a query $Q$ and a document $D$ as sets of token vectors.
They score relevance with Chamfer similarity (also called \maxsim), the sum over the query tokens of each token's maximum inner product with the tokens of $D$.
This \emph{late-interaction} design~\cite{khattab2020colbert} approximates the token-level matching of a cross-encoder while still encoding documents offline.
This fine-grained matching yields strong retrieval accuracy but is far more expensive than single-vector scoring, because each evaluation computes $|Q|\cdot|D|$ inner products, roughly two thousand for a 32-token query and a typical MS MARCO passage.
We study \emph{multi-vector retrieval}: nearest neighbor search over sets of vectors under Chamfer similarity, returning the $k$ documents with the largest Chamfer scores for a query.

\begin{figure*}[t]
  \centering
  \vspace{-1em}
  \includegraphics[width=\textwidth]{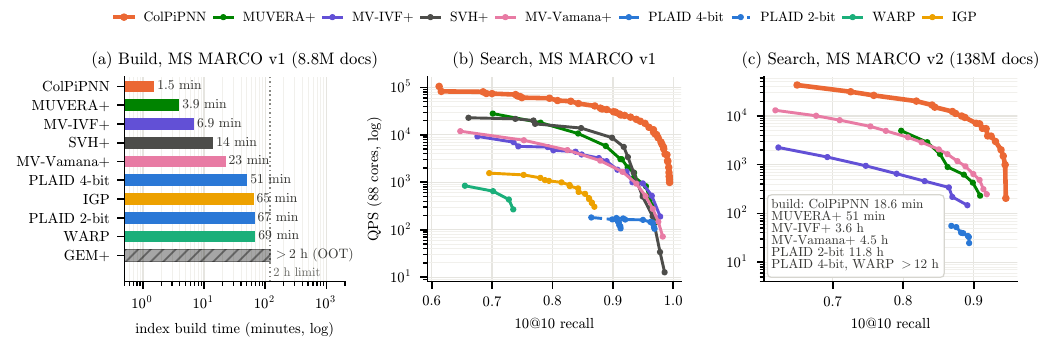}
  \vspace{-2em}
  \caption{\small (a) MS MARCO v1 build time, with search codes (OOT: $>2$\,h). ``+'' marks strengthened baselines, and PLAID, WARP, and IGP use accelerated $k$-means (Section~\ref{sec:exp-setup}). (b, c) Query throughput (88 cores) vs.\ 10@10 recall on MS MARCO v1 and v2 (138M docs, 7.95B tokens).}
  \label{fig:intro}
\end{figure*}

Practical multi-vector retrieval relies on approximate nearest neighbor search (ANNS), yet existing indexes remain slow to build, slow to query at high recall, or both.
Most systems reduce the problem to well-studied single-vector ANNS indexes in one of two ways.
Token-level systems follow what prior work~\cite{dhulipala2024muvera,gowda2026mvivf} calls the \emph{single-vector heuristic}: they index individual tokens with centroid-based inverted lists, hash tables, or token graphs~\cite{santhanam2022plaid,scheerer2025warp,bian2025igp,nardini2024emvb,bian2026gigp,martinico2026tachiom,mo2026vecflowchamfer,engels2023dessert,li2025biovss} and aggregate (``lift'') token matches into candidate documents at query time.
Because a document with a high Chamfer score need not rank near the top for any single query token, these systems must retrieve and lift many token matches to reach high recall.
For example, at 90\% recall on MS MARCO v1 (8.8M passages, 597M tokens), the widely used token-level index PLAID~\cite{santhanam2022plaid} answers only 177 queries per second on 88 cores (Figure~\ref{fig:intro}b).
Reduction methods like MUVERA~\cite{dhulipala2024muvera} instead encode each document as one fixed-dimensional vector, but need thousands of dimensions to approximate Chamfer closely.
Both approaches therefore retrieve far more candidates than they return and rely on expensive reranking to recover recall.

In the more mature single-vector setting, by contrast, proximity graphs such as HNSW~\cite{malkov2020hnsw} and Vamana~\cite{subramanya2019diskann} are the standard for high-recall, low-latency retrieval, answering queries with beam search over a neighborhood graph rather than scanning large candidate lists.
Native multi-vector graphs~\cite{gowda2026mvivf,tian2026gem} apply this idea directly to documents and bypass the single-vector heuristic, yet face two severe bottlenecks at scale.
First, incremental construction inserts each document with a beam search over the partial graph; this \emph{search bottleneck}~\cite{rubel2026pipnn} already stretches large single-vector builds to hours and compounds under Chamfer similarity, where each search step computes thousands of inner products between token pairs (Figure~\ref{fig:intro}a).
Even after we re-engineer \mvvamana with our own Chamfer kernels (our strengthened baselines are marked ``+'' throughout the paper), \mvvamanap still takes 23 minutes to index MS MARCO v1 (down from timing out after 2 hours) and 4.5 hours for MS MARCO v2.
The second bottleneck is query time: even though graph traversal visits far fewer documents than an inverted index, evaluating full-token Chamfer scores on thousands of visited neighbors still leaves beam search slow.
This raises the following open question:
\begin{center}
\fbox{\parbox{0.92\columnwidth}{\centering\emph{Can we efficiently build and query native proximity graphs for multi-vector data at billion-token scale?}}}
\end{center}

In this paper, we answer this question in the affirmative by introducing \colpipnn (pronounced ``Col-Pippin''), a native proximity graph index for multi-vector retrieval.
To build the graph, we introduce \textbf{\emph{build-time lifting}}, which aggregates token matches into candidate neighbors for each document.
It builds on \pipnn~\cite{rubel2026pipnn}, a recently developed single-vector graph builder that avoids the search bottleneck by partitioning the points into small overlapping leaves and connecting near neighbors within each leaf.
Specifically, \colpipnn (1) partitions all token embeddings into overlapping leaves, (2) lifts each document's token matches across all leaves into scores for its candidate neighbors, and (3) evaluates a shortlist of the best candidates with full-token Chamfer similarity and prunes it into the document's neighbors.

Because \colpipnn eliminates document-level search from construction altogether, it avoids the compounded search bottleneck.
Instead, almost all of its build time is spent on cache-friendly dense matrix multiplications (GEMMs) that map directly onto modern matrix hardware, both for within-leaf token comparisons and for Chamfer scoring over each document's shortlisted candidates.

Eliminating document-level search also produces more navigable graphs.
Under the same search implementation, \colpipnn's graphs require 1.6--4.1$\times$ fewer Chamfer comparisons than \mvvamanap's to reach 95\% recall.
They also reach higher recall levels, beyond the point at which \mvvamanap plateaus.
Our ablations (Section~\ref{sec:exp-ablations}) trace this advantage to the fact that \colpipnn{}'s lifting avoids the hub concentration of incremental insertion and yields more diverse, evenly connected neighborhoods than even exact Chamfer candidate selection.

On the search side, graph traversal only needs scores that are good enough to keep the true nearest documents in the beam.
Coarse document representations therefore suffice for navigation, and high-precision scoring is needed only to rerank the final candidates.
\colpipnn's multi-stage search builds on this observation and runs 7--15$\times$ faster than full-token Chamfer beam search on both \colpipnn's and \mvvamanap's graphs.
These gains compound with those of the better graph.

We make the following main contributions:
\begin{enumerate}[leftmargin=15pt]
  \item \textbf{Build-time lifting (Section~\ref{sec:algorithm}).}
  We introduce build-time lifting to construct native multi-vector proximity graphs from overlapping token partitions, bypassing the document-level search bottleneck.
  Because candidate shortlists are known up front, scoring reduces to batched matrix multiplications and scales to billions of tokens on one machine.
  The resulting graphs need 1.6--4.1$\times$ fewer Chamfer comparisons than \mvvamanap at 95\% recall.
  
  \item \textbf{Multi-stage Chamfer graph search (Section~\ref{sec:implementation}).}
  We design a multi-stage beam search of increasing fidelity: (1) an optional coarse filter on short 1-bit document summaries, (2) graph navigation on token-pooled documents (1-bit on text, 8-bit on image pages), and (3) full-token quantized reranking of only the final candidates.
  It runs 7--15$\times$ faster than full-token beam search on both \colpipnn and \mvvamanap graphs.
  \item \textbf{Strengthened baselines and experimental evaluation (Section~\ref{sec:experiments}).}
  We evaluate \colpipnn on twelve text and document-image datasets against eight baseline methods.
  To isolate our algorithmic contribution, we re-engineer prior approaches without altering their algorithms or accuracy, averaging over 17$\times$ faster builds and 13$\times$ faster queries across optimized methods (geometric mean).
  Against these strengthened baselines, which exceed the unmodified state of the art, \colpipnn still builds 2.2$\times$ faster on average than the fastest competitor on each dataset (and 10.8$\times$ faster than \mvvamanap with the same Chamfer kernels).
  It also achieves the highest query throughput on every dataset at every recall level reached by a competitor: 4.5$\times$ higher at 90\% recall and 6.0$\times$ at 95\% on average (Figure~\ref{fig:intro}).
  Of the eight unmodified baselines, four already exceed our 2-hour build limit on FiQA (where \colpipnn builds 50$\times$ faster on average than the four that finish), and six time out on MS MARCO v1.
  On MS MARCO v2 (138M passages, 7.95B tokens), which no unmodified baseline can index within our memory and 12-hour time limits, \colpipnn builds in 18.6 minutes on one machine and serves 7,500 queries per second at 90\% recall.
\end{enumerate}

%% file: 2_background.tex
\section{Preliminaries}\label{sec:background}

\myparagraph{Multi-vector retrieval}
Let $\cP = \{P_1,\ldots,P_n\}$ be a collection of documents, where each $P_i$ is a nonempty set of vectors in $\R^d$ (called \emph{tokens}), and let $M = \sum_{i=1}^n |P_i|$ be the total number of tokens.
A query $Q$ is a set of tokens in the same space.

\begin{definition}[Chamfer similarity]
For sets of vectors $A, B \subset \R^d$, the Chamfer similarity (also called \maxsim) is
\begin{align*}
    \chamfer(A,B) := \sum_{a \in A} \max_{b \in B}  \langle a,b\rangle.
\end{align*}
\end{definition}

One evaluation, which we call a \emph{Chamfer comparison}, computes $|A|\cdot|B|$ inner products.
Chamfer similarity is asymmetric.
When we compare two documents during index construction, the tokens of the source document $A$ play the role of query tokens.
Given a query $Q$, \emph{multi-vector retrieval} asks for the set $\mathcal K$ of the $k$ documents with the largest $\chamfer(Q, P_i)$.
An approximate method returns a set $\mathcal K'$ of $k'$ documents, and its $k@k'$ recall is $|\mathcal K\cap\mathcal K'|/k$, averaged over the queries.
We report 10@10 recall throughout.

\myparagraph{Token-to-document lifting}
Most multi-vector retrieval systems retrieve tokens rather than documents (colloquially referred to as the single-vector heuristic~\cite{dhulipala2024muvera,gowda2026mvivf}).
For each query token, they find document tokens with large inner products, using inverted lists over token centroids (PLAID~\cite{santhanam2022plaid}), locality-sensitive hashing (DESSERT~\cite{engels2023dessert}), or a single-vector proximity graph over all tokens (\mvsic's \svh~\cite{gowda2026mvivf}).
They then aggregate these matches into scores for the documents that contain them and rerank the best candidates with Chamfer similarity.
We call this aggregation \emph{lifting}.
\xtr~\cite{lee2023xtr} scores a candidate document $B$ from the retrieved matches alone, and WARP~\cite{scheerer2025warp} adopts this scoring.
Each query token contributes its largest retrieved score in $B$ or, if it retrieved no token of $B$, the smallest score it retrieved as an imputed value.
This imputation is closely related to classical work on top-$k$ aggregation by Fagin et al.~\cite{fagin2003optimal}.
In Section~\ref{sec:lifting} we extend score imputation with a coverage penalty for constructing \colpipnn{} indices.

\myparagraph{Graph indexes and beam search}
A graph index is a directed graph $G$ with one vertex per document and at most $R$ out-neighbors per vertex.
Queries run beam search (Algorithm~\ref{alg:beam}).
Starting from an entry vertex, the search repeatedly expands the best unexpanded vertex in a beam of at most $L$ candidates, scores its unseen neighbors (Line~\ref{line:beam-score}), and keeps the $L$ best candidates.
Once every vertex in the beam has been expanded, it returns the $k$ best candidates (Line~\ref{line:beam-return}).
The beam width $L$ trades work for recall, and we measure the work of a search by its number of similarity comparisons (Chamfer comparisons in Algorithm~\ref{alg:beam}).

\begin{algorithm}[t]
\small
\Input{Graph $G$; entry vertex $s$; query $Q$; beam width $L$; result size $k$}
\Output{$k$ approximate nearest documents of $Q$}
$B\gets\{s\}$; $V\gets\emptyset$; $S\gets\{s\}$\tcp*{beam, expanded, seen}
\While{$B\setminus V\neq\emptyset$}{
  $p\gets\arg\max_{u\in B\setminus V}\chamfer(Q,u)$; $V\gets V\cup\{p\}$\;
  \ForEach{$u\in N_G(p)\setminus S$}{
    $S\gets S\cup\{u\}$; Compute $\chamfer(Q,u)$; $B\gets B\cup\{u\}$\;\nllabel{line:beam-score}
  }
  Keep the $L$ candidates in $B$ with the largest scores\;
}
\Return{the $k$ candidates in $B$ with the largest scores}\;\nllabel{line:beam-return}
\caption{\small Beam search.}
\label{alg:beam}
\end{algorithm}

\myparagraph{Incremental construction}
Vamana~\cite{subramanya2019diskann} and HNSW~\cite{malkov2020hnsw} construct their graph indices incrementally.
To insert a vertex $p$, they run a beam search for $p$ on the partial graph and prune the visited candidates to at most $R$ neighbors.
Vamana's pruning rule, \robustprune, repeatedly keeps the closest remaining candidate $c$ and discards candidates that are closer to $c$ than to $p$ by a factor controlled by a parameter $\alpha$.
They then add the reverse edges and prune each neighbor whose list exceeds $R$.
\mvvamana~\cite{gowda2026mvivf} applies Vamana directly to documents under Chamfer similarity, so each step of an insertion's beam search is a Chamfer comparison.

\myparagraph{\pipnn}
\pipnn~\cite{rubel2026pipnn} builds single-vector graphs without beam search.
It recursively partitions the points by randomized ball carving.
Each step samples a set of leaders and assigns each point to its closest leader, or, at the top levels, to several closest leaders (\emph{fanout}), so that the partitions overlap.
The recursion stops at leaves of at most $\ell$ points.
Within each leaf, \pipnn computes all pairwise similarities with dense matrix multiplication and streams each point's closest leaf-mates as candidate edges into \textsc{HashPrune}, which maintains a bounded, directionally diverse neighbor list per point.

\myparagraph{Quantization and token pooling}
Rotation-based scalar quantizers~\cite{vargaftik2022eden,gao2024rabitq,zandieh2025turboquant} apply a shared random rotation to all vectors so that their coordinates are approximately identically distributed, quantize each coordinate independently, and, for multi-bit codes, store one scale per vector.
We use three such formats.
\emph{RSQ8} is rotated scalar quantization with 8 bits per coordinate and uniform levels, \emph{TQ4} is a 4-bit variant of TurboQuant~\cite{zandieh2025turboquant} whose levels follow a Lloyd--Max codebook, and 1-bit codes keep the sign of each rotated coordinate.
Ward pooling~\cite{ward1963hierarchical,clavie2024pooling} shortens a document by agglomeratively merging its most similar tokens until no two remaining groups are within a distance threshold $t$, and represents each group by its normalized centroid.

%% file: 3_colpipnn.tex
\section{ColPiPNN: Graph Construction via Build-Time Lifting}\label{sec:algorithm}

\input{figs/pipeline}

Building a graph index requires gathering candidate neighbors for each document before pruning them into final edges.
Incremental builders like \mvvamana find candidates via beam searches that discover documents one expansion at a time, so comparisons cannot be batched in advance.
Even in our accelerated \mvvamanap baseline, insertion accounts for 90--97\% of build time across our datasets, and a beam search at its construction width ($L=128$) evaluates 2,300--3,400 Chamfer comparisons on the finished graph.

Applied directly to documents, \pipnn's partitioning (Section~\ref{sec:background}) would still require Chamfer comparisons both to assign each document to its closest leaders and to compare all pairs of documents within each leaf.

\myparagraph{\colpipnn{} Overview}
\colpipnn partitions \emph{tokens} instead of documents and turns the resulting token matches into document candidates by \emph{lifting} them once at build time.
Figure~\ref{fig:pipeline} illustrates its three steps and Algorithm~\ref{alg:lift} gives pseudocode: overlapping token partitions (Section~\ref{sec:token-candidates}), lifting (Section~\ref{sec:lifting}), and scoring and pruning each shortlist (Section~\ref{sec:prune}).
Because all candidate shortlists are determined without searching the graph, the document-level Chamfer comparisons are known in advance and can be batched.

\input{algo/lift}

\subsection{Overlapping Token Partitions}\label{sec:token-candidates}

We flatten the collection into its $M$ token embeddings, where each token remembers the identifier of its document.
Like \pipnn, we partition the tokens recursively via randomized ball carving (Line~\ref{line:partition}).
Each subproblem samples a small fraction of its tokens as leaders and assigns each token to its closest leader by inner product.
The recursion stops at leaves of at most $\ell$ tokens.

\myparagraph{Fanout}
Assigning each token to only its closest leader produces disjoint leaves, which can separate nearby tokens across partition boundaries.
As in \pipnn, we introduce overlap by assigning each token to its $f$ closest leaders.
Single-vector \pipnn uses larger fanouts across multiple levels.
Multi-vector documents need much less fanout, likely because a document's many tokens already give neighboring documents many chances to share a leaf.
In particular, we use only $f=2$ at the top level.
Appendix~\appref{app:experiments} (Figure~\appref{fig:abl-fanout}) ablates fanout.

\myparagraph{Token lists}
Within each leaf $\lambda$, we compute the inner products between all pairs of its tokens with one dense matrix multiplication (Line~\ref{line:gemm}).
Since the vertices of our graph are documents, we aggregate these inner products by document.
For a token $a$ of document $A$ and another document $B$ with tokens in $\lambda$, let
\begin{align*}
  v_{a,\lambda}(B) = \max_{b\in B\cap\lambda}\langle a,b\rangle
\end{align*}
be the best match of $a$ among the tokens of $B$ in the leaf.
Each token keeps the $\kappa$ documents with the largest values in a per-leaf list $L_{a,\lambda}$.
Because top-level fanout assigns each token to $f$ leaves ($f=2$ by default), we merge its per-leaf lists by taking the maximum score for each document and retain the $\kappa$ best documents in a single \emph{token list} $L_a$ (Line~\ref{line:merge}).
We write $v_a(B)$ for the score of $B\in L_a$.
Each token list $L_a$ thus acts as an approximate top-$\kappa$ search result for token $a$, computed in batch across the whole collection.

\subsection{Lifting Token Evidence to Document Scores}\label{sec:lifting}

For a source document $A$, the union of its token lists defines the candidate pool
\begin{align*}
  \mathcal C_A=\bigcup_{a\in A} L_a,
\end{align*}
which contains at most $\kappa|A|$ documents.
A candidate $B\in\mathcal C_A$ typically appears in the lists of only some tokens of $A$, so its observed scores give an incomplete view of $\chamfer(A,B)$.
To score $B$ from these partial lists, let $\tau_a$ be the smallest score in $L_a$, or zero if $L_a$ is empty, and let $c_A(B)=|\{a\in A:B\in L_a\}|$ be the number of tokens of $A$ whose lists contain $B$.
We estimate
\begin{equation}\label{eq:lift}
  \estchamfer(A,B) = \sum_{\substack{a\in A\\B\in L_a}}v_a(B) + \sum_{\substack{a\in A\\B\notin L_a}}\tau_a  -\gamma\left(|A|-c_A(B)\right).
\end{equation}
Each token of $A$ contributes its observed score $v_a(B)$ if $B\in L_a$ and the imputed value $\tau_a$ otherwise.
The last term is a \emph{coverage penalty} that subtracts $\gamma\geq0$ for each token of $A$ whose list omits $B$, which favors candidates observed by many tokens of $A$.
The parameter $\gamma$ interpolates between two extremes: setting $\gamma=0$ reduces to score imputation alone (as in \xtr~\cite{lee2023xtr} at query time), whereas a large $\gamma$ ranks candidates by $c_A(B)$, the number of tokens of $A$ that \emph{vote} for $B$, and uses margins above $\tau_a$ only to break ties.
We keep the $C$ candidates with the largest estimates as the \emph{shortlist} $\mathcal N_A$ (Line~\ref{line:lift}).

Because every token $a\in A$ with $B\notin L_a$ contributes $\tau_a-\gamma$, subtracting $\sum_{a\in A}(\tau_a-\gamma)$ (which depends only on $A$) from Equation~\eqref{eq:lift} leaves $\sum_{a\in A:\,B\in L_a}(v_a(B)-\tau_a+\gamma)$.
Ranking $\mathcal C_A$ therefore scans only the observed entries of $A$'s token lists (at most $\kappa|A|$ entries) and computes no inner products.
Section~\ref{sec:exp-ablations} (Figure~\ref{fig:abl-estimator}) shows that the coverage penalty improves shortlist accuracy over pure imputation ($\gamma=0$).
Already at $\gamma=0.2$, the estimate ranks candidates nearly identically to the vote count, because observed scores within a leaf exceed the list minimum $\tau_a$ only slightly, so the penalty dominates.
In practice, lifting therefore ranks candidates by their votes, and Equation~\eqref{eq:lift} explains why votes work: they are score imputation with a dominant coverage penalty.

\subsection{Scoring and Pruning the Shortlist}\label{sec:prune}

The shortlist is small enough to simply score on all tokens.
For each $B\in\mathcal N_A$, we compute $\chamfer(A,B)$ and normalize it by the number of tokens of the source,
\begin{align*}
  \bar s(A,B)=\chamfer(A,B)/|A|,
\end{align*}
so that \robustprune can compare scores from sources of different lengths (Line~\ref{line:score}).
We then prune the shortlist with \robustprune (Line~\ref{line:prune}).
In order of decreasing $\bar s(A,\cdot)$, \robustprune keeps the most similar remaining candidate $p^\ast$ as a neighbor and discards each remaining candidate $c$ with $\alpha\cdot\bar s(p^\ast,c)\geq\bar s(A,c)$, which for $\alpha=1$ means that $c$ is at least as similar to $p^\ast$ as to $A$.
It stops after $R$ neighbors or when no candidates remain.

Because lifting delivers all of a document's candidates at once, \robustprune replaces \pipnn's streaming \textsc{HashPrune}.
Finally, we add the reverse of each edge (Line~\ref{line:reverse}).
A document whose list then exceeds $R$ neighbors is pruned again with \robustprune, reusing the scores of its shortlist and scoring only its new reverse neighbors.
For offline tasks like clustering or deduplication, keeping the top-$k$ scored candidates instead of pruning builds a directed Chamfer $k$-NN graph (Section~\ref{sec:exp-ablations}).

\subsection{Implementation Details}\label{sec:build-scale}

\myparagraph{Int8 matrix kernels}
\colpipnn computes all inner products of the construction on int8 codes of the tokens with the CPU's matrix units (AMX), from the leader assignments and the leaf computations to the Chamfer comparisons of the document stage.
The codes share a single scale for the whole collection.
A Chamfer comparison is a small matrix product between the tokens of the two documents, followed by a maximum over the tokens of the candidate and a sum over the tokens of the source.
Since all comparisons of a document are known in advance, we compute them in batches that reuse the tokens of the source across its candidates.
To reuse cached candidates across documents as well, the document stage visits similar documents consecutively, ordering them by the closest leaders of their mean-pooled token vectors.

\myparagraph{Building from compressed tokens}
When fp32 tokens exceed memory, as on MS MARCO v2 (4.07\,TB), \colpipnn builds from TQ4 codes (Section~\ref{sec:background}) and decodes them to int8 on the fly, yielding essentially identical graphs at much lower memory (Appendix~\appref{app:experiments}).

%% file: figs/pipeline.tex
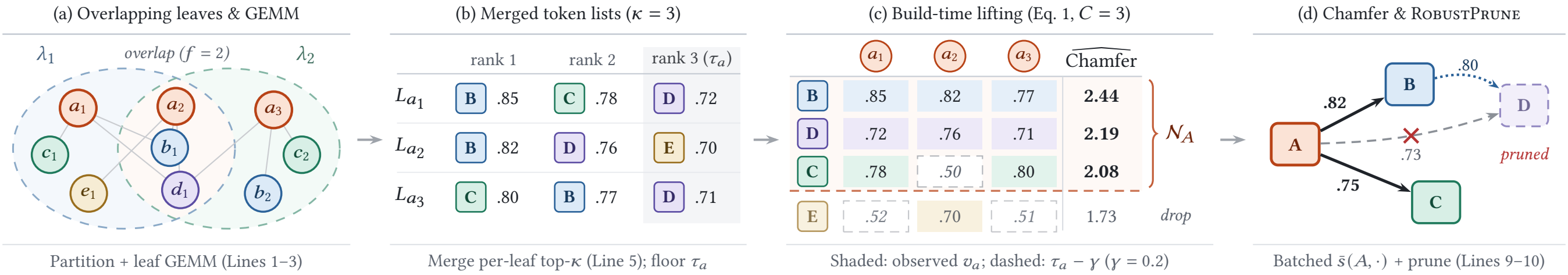
\begin{figure*}[t]
  \centering
  \definecolor{colAFill}{HTML}{FBE3D6}%
  \definecolor{colAInk}{HTML}{B84317}%
  \definecolor{colAText}{HTML}{6E2308}%
  \definecolor{colBFill}{HTML}{DCEAF7}%
  \definecolor{colBInk}{HTML}{2B6299}%
  \definecolor{colBText}{HTML}{16395C}%
  \definecolor{colCFill}{HTML}{D8EFE6}%
  \definecolor{colCInk}{HTML}{1F7A5C}%
  \definecolor{colCText}{HTML}{104A37}%
  \definecolor{colDFill}{HTML}{E7E2F6}%
  \definecolor{colDInk}{HTML}{5C4DA3}%
  \definecolor{colDText}{HTML}{342A66}%
  \definecolor{colEFill}{HTML}{F6ECD4}%
  \definecolor{colEInk}{HTML}{996E1E}%
  \definecolor{colEText}{HTML}{593E0C}%
  \definecolor{inkDark}{HTML}{1F2329}%
  \definecolor{inkMid}{HTML}{59606B}%
  \definecolor{ruleCol}{HTML}{C6CCD4}%
  \definecolor{tintCol}{HTML}{F4F5F7}%
  \definecolor{pruneRed}{HTML}{B53333}%
  \resizebox{\textwidth}{!}{%
    \begin{tikzpicture}[
        font=\scriptsize, >={Stealth[length=4.2pt,width=2.9pt]},
        hdr/.style={font=\scriptsize, text=inkDark, anchor=base},
        note/.style={font=\fontsize{5.8}{6.6}\selectfont, text=inkMid, anchor=center},
        tok/.style={circle, line width=0.65pt, inner sep=0pt, minimum size=11.8pt, font=\fontsize{6.1}{6.2}\selectfont},
        miniA/.style={circle, line width=0.55pt, inner sep=0pt, minimum size=10.0pt, fill=colAFill, draw=colAInk, text=colAText, font=\fontsize{5.6}{5.8}\selectfont},
        ta/.style={tok, fill=colAFill, draw=colAInk, line width=0.8pt, text=colAText},
        tb/.style={tok, fill=colBFill, draw=colBInk, text=colBText},
        tc/.style={tok, fill=colCFill, draw=colCInk, text=colCText},
        td/.style={tok, fill=colDFill, draw=colDInk, text=colDText},
        te/.style={tok, fill=colEFill, draw=colEInk, text=colEText},
        badge/.style={rectangle, rounded corners=1.4pt, line width=0.5pt, inner sep=0pt, minimum width=9.6pt, minimum height=9.6pt, font=\fontsize{5.8}{6}\selectfont\bfseries},
        bB/.style={badge, fill=colBFill, draw=colBInk, text=colBText},
        bC/.style={badge, fill=colCFill, draw=colCInk, text=colCText},
        bD/.style={badge, fill=colDFill, draw=colDInk, text=colDText},
        bE/.style={badge, fill=colEFill, draw=colEInk, text=colEText},
        doc/.style={rectangle, rounded corners=2.2pt, line width=0.7pt, inner sep=0pt, minimum width=15.5pt, minimum height=13.5pt, font=\scriptsize\bfseries},
        cell/.style={rectangle, inner sep=0pt, minimum width=21pt, minimum height=10.0pt, font=\fontsize{6.2}{6.6}\selectfont, anchor=center},
        flow/.style={->, line width=0.75pt, ruleCol!80!black}
      ]

      \foreach \xL/\xR/\title in {
        0.00/3.95/{(a) Overlapping leaves \& GEMM},
        4.40/8.45/{(b) Merged token lists ($\kappa=3$)},
        8.90/13.75/{(c) Build-time lifting (Eq.~\ref{eq:lift}, $C=3$)},
        14.20/17.75/{(d) Chamfer \& \textsc{RobustPrune}}
      } {
        \node[hdr] at ({0.5*(\xL+\xR)},2.92) {\title};
        \draw[ruleCol, line width=0.5pt] (\xL,2.75) -- (\xR,2.75);
        \draw[ruleCol!65, line width=0.35pt] (\xL,0.36) -- (\xR,0.36);
      }

      \draw[flow] (4.03,1.55) -- (4.32,1.55);
      \draw[flow] (8.53,1.55) -- (8.82,1.55);
      \draw[flow] (13.83,1.55) -- (14.12,1.55);

      \fill[colBFill!32] (1.38,1.45) ellipse (1.26cm and 0.91cm);
      \fill[colCFill!32] (2.57,1.45) ellipse (1.26cm and 0.91cm);
      \begin{scope}
        \clip (1.38,1.45) ellipse (1.26cm and 0.91cm);
        \fill[colAFill!22] (2.57,1.45) ellipse (1.26cm and 0.91cm);
      \end{scope}
      \draw[colBInk!55, dashed, line width=0.55pt] (1.38,1.45) ellipse (1.26cm and 0.91cm);
      \draw[colCInk!55, dashed, line width=0.55pt] (2.57,1.45) ellipse (1.26cm and 0.91cm);

      \node[font=\scriptsize, text=colBText!80] at (0.50,2.52) {$\lambda_1$};
      \node[font=\scriptsize, text=colCText!80] at (3.45,2.52) {$\lambda_2$};
      \node[font=\fontsize{5.6}{6}\selectfont\itshape, text=inkMid] at (1.975,2.52) {overlap ($f=2$)};

      \coordinate (pA1) at (0.86,1.91);
      \coordinate (pC1) at (0.54,1.38);
      \coordinate (pE1) at (0.98,0.94);
      \coordinate (pA2) at (1.97,1.93);
      \coordinate (pB1) at (1.90,1.46);
      \coordinate (pD1) at (2.02,0.98);
      \coordinate (pA3) at (3.08,1.89);
      \coordinate (pC2) at (3.40,1.38);
      \coordinate (pB2) at (2.96,0.94);

      \foreach \u/\v in {pA1/pC1, pA1/pB1, pA1/pD1, pA2/pB1, pA2/pD1, pA2/pE1, pA3/pC2, pA3/pB2, pA3/pD1} {
        \draw[inkMid!32, line width=0.4pt] (\u) -- (\v);
      }

      \node[ta] at (pA1) {$a_1$};
      \node[tc] at (pC1) {$c_1$};
      \node[te] at (pE1) {$e_1$};
      \node[ta] at (pA2) {$a_2$};
      \node[tb] at (pB1) {$b_1$};
      \node[td] at (pD1) {$d_1$};
      \node[ta] at (pA3) {$a_3$};
      \node[tc] at (pC2) {$c_2$};
      \node[tb] at (pB2) {$b_2$};

      \node[note] at (1.975,0.16) {Partition + leaf GEMM (Lines~\ref{line:partition}--\ref{line:leafcall})};

      \fill[tintCol] (7.28,0.60) rectangle (8.38,2.60);

      \node[font=\fontsize{5.8}{6.4}\selectfont, text=inkMid] at (5.58,2.47) {rank 1};
      \node[font=\fontsize{5.8}{6.4}\selectfont, text=inkMid] at (6.70,2.47) {rank 2};
      \node[font=\fontsize{5.8}{6.4}\selectfont, text=inkDark!85] at (7.83,2.47) {rank 3 ($\tau_a$)};
      \draw[ruleCol, line width=0.4pt] (4.48,2.30) -- (8.38,2.30);

      \draw[ruleCol!45, line width=0.3pt] (4.48,1.74) -- (8.38,1.74);
      \draw[ruleCol!45, line width=0.3pt] (4.48,1.18) -- (8.38,1.18);

      \node[font=\scriptsize, text=inkDark, anchor=east] at (4.94,2.02) {$L_{a_1}$};
      \node[bB] at (5.32,2.02) {B}; \node[font=\fontsize{6.3}{6.8}\selectfont, text=inkDark, anchor=west] at (5.50,2.02) {.85};
      \node[bC] at (6.44,2.02) {C}; \node[font=\fontsize{6.3}{6.8}\selectfont, text=inkDark, anchor=west] at (6.62,2.02) {.78};
      \node[bD] at (7.57,2.02) {D}; \node[font=\fontsize{6.3}{6.8}\selectfont, text=inkDark, anchor=west] at (7.75,2.02) {.72};

      \node[font=\scriptsize, text=inkDark, anchor=east] at (4.94,1.46) {$L_{a_2}$};
      \node[bB] at (5.32,1.46) {B}; \node[font=\fontsize{6.3}{6.8}\selectfont, text=inkDark, anchor=west] at (5.50,1.46) {.82};
      \node[bD] at (6.44,1.46) {D}; \node[font=\fontsize{6.3}{6.8}\selectfont, text=inkDark, anchor=west] at (6.62,1.46) {.76};
      \node[bE] at (7.57,1.46) {E}; \node[font=\fontsize{6.3}{6.8}\selectfont, text=inkDark, anchor=west] at (7.75,1.46) {.70};

      \node[font=\scriptsize, text=inkDark, anchor=east] at (4.94,0.90) {$L_{a_3}$};
      \node[bC] at (5.32,0.90) {C}; \node[font=\fontsize{6.3}{6.8}\selectfont, text=inkDark, anchor=west] at (5.50,0.90) {.80};
      \node[bB] at (6.44,0.90) {B}; \node[font=\fontsize{6.3}{6.8}\selectfont, text=inkDark, anchor=west] at (6.62,0.90) {.77};
      \node[bD] at (7.57,0.90) {D}; \node[font=\fontsize{6.3}{6.8}\selectfont, text=inkDark, anchor=west] at (7.75,0.90) {.71};

      \node[note] at (6.425,0.16) {Merge per-leaf top-$\kappa$ (Line~\ref{line:merge}); floor $\tau_a$};

      \fill[colAFill!22] (8.94,0.97) rectangle (12.94,2.27);

      \node[miniA] at (9.92,2.50) {$a_1$};
      \node[miniA] at (10.76,2.50) {$a_2$};
      \node[miniA] at (11.60,2.50) {$a_3$};
      \node[font=\fontsize{6.0}{6.6}\selectfont, text=inkDark] at (12.48,2.49) {$\estchamfer$};
      \draw[ruleCol, line width=0.4pt] (8.94,2.27) -- (12.94,2.27);
      \draw[ruleCol!75, line width=0.35pt] (12.04,0.52) -- (12.04,2.27);

      \node[bB] at (9.20,2.05) {B};
      \node[cell, fill=colBFill!75, text=inkDark] at (9.92,2.05) {.85};
      \node[cell, fill=colBFill!75, text=inkDark] at (10.76,2.05) {.82};
      \node[cell, fill=colBFill!75, text=inkDark] at (11.60,2.05) {.77};
      \node[font=\fontsize{6.4}{6.8}\selectfont\bfseries, text=inkDark] at (12.48,2.05) {2.44};

      \node[bD] at (9.20,1.62) {D};
      \node[cell, fill=colDFill!75, text=inkDark] at (9.92,1.62) {.72};
      \node[cell, fill=colDFill!75, text=inkDark] at (10.76,1.62) {.76};
      \node[cell, fill=colDFill!75, text=inkDark] at (11.60,1.62) {.71};
      \node[font=\fontsize{6.4}{6.8}\selectfont\bfseries, text=inkDark] at (12.48,1.62) {2.19};

      \node[bC] at (9.20,1.19) {C};
      \node[cell, fill=colCFill!75, text=inkDark] at (9.92,1.19) {.78};
      \node[cell, fill=white, draw=inkMid!45, densely dashed, line width=0.4pt, text=inkMid] at (10.76,1.19) {\textit{.50}};
      \node[cell, fill=colCFill!75, text=inkDark] at (11.60,1.19) {.80};
      \node[font=\fontsize{6.4}{6.8}\selectfont\bfseries, text=inkDark] at (12.48,1.19) {2.08};

      \draw[colAInk!75, densely dashed, line width=0.6pt] (8.94,0.97) -- (12.94,0.97);

      \draw[colAInk!85, line width=0.6pt, decorate, decoration={brace, amplitude=2.5pt}]
        (13.02,2.23) -- (13.02,1.01);
      \node[font=\scriptsize, text=colAText, anchor=west, inner sep=1pt]
        at (13.15,1.62) {$\mathcal{N}_A$};

      \node[bE, opacity=0.7] at (9.20,0.68) {E};
      \node[cell, fill=white, draw=inkMid!35, densely dashed, line width=0.4pt, text=inkMid!80] at (9.92,0.68) {\textit{.52}};
      \node[cell, fill=colEFill!75, text=inkDark!70] at (10.76,0.68) {.70};
      \node[cell, fill=white, draw=inkMid!35, densely dashed, line width=0.4pt, text=inkMid!80] at (11.60,0.68) {\textit{.51}};
      \node[font=\fontsize{6.2}{6.6}\selectfont, text=inkMid] at (12.48,0.68) {1.73};
      \node[font=\fontsize{5.6}{6}\selectfont\itshape, text=inkMid, anchor=west, inner sep=1pt]
        at (13.10,0.68) {drop};

      \node[note] at (11.325,0.16) {Shaded: observed $v_a$; dashed: $\tau_a-\gamma$ ($\gamma=0.2$)};

      \node[doc, fill=colAFill, draw=colAInk, line width=0.9pt, text=colAText] (docA) at (14.68,1.50) {A};
      \node[doc, fill=colBFill, draw=colBInk, text=colBText] (docB) at (15.98,2.18) {B};
      \node[doc, fill=colDFill!55, draw=colDInk!65, densely dashed, line width=0.6pt, text=colDText!70] (docD) at (17.28,1.94) {D};
      \node[doc, fill=colCFill, draw=colCInk, text=colCText] (docC) at (16.28,0.84) {C};

      \draw[->, line width=0.95pt, inkDark] (docA) -- (docB)
        node[midway, above left, inner sep=1.4pt, font=\fontsize{6.0}{6.2}\selectfont\bfseries, text=inkDark] {.82};
      \draw[->, line width=0.95pt, inkDark] (docA) -- (docC)
        node[midway, below left, inner sep=1.4pt, font=\fontsize{6.0}{6.2}\selectfont\bfseries, text=inkDark] {.75};

      \draw[->, densely dashed, line width=0.65pt, inkMid!70] (docA) to[bend right=8]
        coordinate[pos=0.50] (pruneX) (docD);
      \draw[pruneRed, line width=0.85pt]
        ([xshift=-2.3pt,yshift=-2.3pt]pruneX) -- ([xshift=2.3pt,yshift=2.3pt]pruneX)
        ([xshift=-2.3pt,yshift=2.3pt]pruneX) -- ([xshift=2.3pt,yshift=-2.3pt]pruneX);
      \node[font=\fontsize{5.8}{6}\selectfont, text=inkMid, below, inner sep=1pt]
        at ([yshift=-3.0pt]pruneX) {.73};

      \draw[->, densely dotted, line width=0.8pt, colBInk, >={Stealth[length=3.4pt,width=2.4pt]}]
        (docB) to[bend left=24]
        node[midway, above, inner sep=1.2pt, font=\fontsize{5.8}{6}\selectfont, text=colBText] {.80} (docD);

      \node[font=\fontsize{5.6}{6}\selectfont\itshape, text=pruneRed, anchor=north]
        at (17.28,1.58) {pruned};

      \node[note] at (15.975,0.16) {Batched $\bar s(A,\cdot)$ + prune (Lines~\ref{line:score}--\ref{line:prune})};
    \end{tikzpicture}%
  }
  \caption{\small Build-time lifting for $A = \{a_1, a_2, a_3\}$ (Alg.~\ref{alg:lift}): (a) overlapping leaves and leaf GEMMs, (b) merged top-$\kappa$ lists $L_a$ with floors $\tau_a$, (c) Eq.~\eqref{eq:lift} lifting to shortlist $\mathcal{N}_A = \{B, D, C\}$, and (d) batched Chamfer $\bar s(A,\cdot)$ and \robustprune ($B$ prunes $D$ since $\bar s(B,D) \ge \bar s(A,D)$).}
  \label{fig:pipeline}
\end{figure*}

%% file: algo/lift.tex
\begin{algorithm}[t]
\small
\SetKwProg{Proc}{Procedure}{:}{}
\SetKwFunction{LeafMatches}{LeafMatches}
\SetKwFunction{Partition}{Partition}
\Input{Documents $\mathcal P$; leaf size $\ell$; fanout $f$; list length $\kappa$; coverage penalty $\gamma$; shortlist size $C$; degree $R$; pruning $\alpha$.}
\Output{Document graph $G$.}
$\mathcal{B}\gets\Partition{\text{tokens of }$\mathcal{P}$, $\ell$, $f$}$\tcp*{overlapping leaves}\nllabel{line:partition}
\parfor{$\lambda\in\mathcal B$}{
  \LeafMatches{$\lambda$}\tcp*{per-leaf matches}\nllabel{line:leafcall}
}
\parfor{each token $a$ of $\mathcal P$}{
  $L_a\gets$ merge $\{L_{a,\lambda}:a\in\lambda\}$ to top-$\kappa$ documents (max score)\;\nllabel{line:merge}\label{line:leaves}
}
\parfor{$A\in\mathcal P$}{
  $\mathcal C_A\gets\bigcup_{a\in A}L_a$\tcp*{candidate pool}
  $\mathcal N_A\gets$ top-$C$ documents in $\mathcal C_A$ by $\estchamfer(A,\cdot)$ (Eq.~\ref{eq:lift})\;\nllabel{line:lift}
  Compute $\bar s(A,B)=\chamfer(A,B)/|A|$ for all $B\in\mathcal N_A$\;\nllabel{line:score}
  $G_{\mathrm{fwd}}(A)\gets\robustprune(A,\mathcal N_A,R,\alpha)$\;\nllabel{line:prune}
}
\parfor{$A\in\mathcal P$}{
  $G(A)\gets G_{\mathrm{fwd}}(A)\cup\{B:A\in G_{\mathrm{fwd}}(B)\}$\tcp*{reverse edges}\nllabel{line:reverse}
  \If{$|G(A)|>R$}{
    $G(A)\gets\robustprune(A,G(A),R,\alpha)$\;
  }
}
\Return{$G$}\;
\BlankLine
\Proc{\LeafMatches{$\lambda$}}{
  $S\gets$ pairwise inner products of tokens in $\lambda$\tcp*{one GEMM}\nllabel{line:gemm}
  \ForEach{token $a\in\lambda$ (of document $A$)}{
    $v_{a,\lambda}(B)\gets\max_{b\in B\cap\lambda}S_{ab}$ for each $B\neq A$ with $B\cap\lambda\neq\emptyset$\;
    $L_{a,\lambda}\gets$ top-$\kappa$ documents $B$ by $v_{a,\lambda}(B)$\;
  }
}
\caption{\small \colpipnn graph construction.}
\label{alg:lift}
\end{algorithm}

%% file: 4_implementation.tex
\section{ColPiPNN: Multi-Stage Search}\label{sec:implementation}

Even on a high-quality graph, beam search scores thousands of neighbors per query (Line~\ref{line:beam-score} of Algorithm~\ref{alg:beam}), and each neighbor requires a full-token Chamfer comparison.
Single-vector graph libraries reduce this cost by navigating on compact codes and rescoring only the final candidates at higher precision~\cite{subramanya2019diskann,salwasser2026ginger}, and \mvsic's \mvvamana search~\cite{gowda2026mvivf} applies this idea using 4-bit codes of all tokens.
For multi-vector documents, however, token count matters as much as per-token precision because comparing a query $Q$ with a document $B$ costs $|Q|\cdot|B|$ inner products.

\myparagraph{Search Overview}
During traversal, similarity scores only guide which vertex to expand next and which candidates stay in the beam, so coarse approximations suffice as long as the true nearest documents reach the top $r$ candidates retained for reranking.
Algorithm~\ref{alg:search} therefore replaces the single full-token Chamfer score of standard beam search (Algorithm~\ref{alg:beam}) with three stages of increasing fidelity: a coarse filter on 16-token document summaries skips neighbors unlikely to enter the beam (Line~\ref{line:s-filter}), 1-bit navigation codes of token-pooled documents rank the survivors (Line~\ref{line:s-nav}), and full-token Chamfer similarity reranks only the final $r$ candidates (Line~\ref{line:s-rerank}).
Query pooling and the coarse filter are optional, and Section~\ref{sec:experiments} evaluates each stage across recall levels.

\subsection{Navigation Codes and Reranking}\label{sec:search-nav}

\myparagraph{Navigation codes}
When building the index, \colpipnn pools similar tokens within each document with Ward's method (Section~\ref{sec:background}) and stores each pooled token as a 1-bit code.
For a query $Q$ whose tokens carry weights $w_q$ (all equal to one unless the query is compressed), the navigation score of a document $B$ with pooled tokens $\tilde B$ is
\begin{equation}\label{eq:nav}
  \mathrm{nav}(Q,B)=\frac{1}{\sum_{q}w_q}\sum_{q\in Q}w_q\max_{b\in\tilde B}\left\{1-\frac{2\,h(q,b)}{d}\right\},
\end{equation}
where $h(q,b)$ is the Hamming distance between the 1-bit codes of $q$ and $b$.
This score approximates $\chamfer(Q,B)/|Q|$, and maximizing over $\tilde B$ reduces to minimizing Hamming distance, so scoring each token pair uses bitwise XOR and population count.

\myparagraph{Query compression}
Following prior work~\cite{gowda2026mvivf}, \colpipnn can also pool query tokens with Ward's method for navigation, weighting each pooled token by the number of query tokens it replaces.
Query compression applies only to navigation, while the coarse filter uses an 8-token summary and reranking uses the full query.

\myparagraph{Reranking}
Once the beam converges, \colpipnn rescores its top $r$ candidates using Chamfer similarity between the full query and RSQ8 codes of all candidate tokens, and returns the top $k$ (Line~\ref{line:s-rerank}).

\input{algo/search}

\subsection{Coarse Filter}\label{sec:search-filter}

Navigation scoring still examines all pooled tokens of each candidate, even though most visited neighbors are far from the query.
On collections whose navigation codes exceed the cache, scoring these distant neighbors becomes a bottleneck, so a coarse filter screens them out cheaply.
When building the index, \colpipnn summarizes each document into at most 16 centroids via spherical $k$-means over its tokens and stores them as 1-bit codes.
At query time, it summarizes the query into 8 centroids in the same way, weighting each centroid by its cluster size.
The coarse score $c(\bar Q,B)$ evaluates Equation~\eqref{eq:nav} between the query summary $\bar Q$ and the summary of $B$.
Because Equation~\eqref{eq:nav} normalizes by the total weight, $c(\bar Q,B)$ and $\mathrm{nav}(\tilde Q,B)$ both estimate $\chamfer(Q,B)/|Q|$ and are directly comparable.
Before the beam holds $L$ candidates, every unseen neighbor is scored on its navigation codes.
Once the beam is full with smallest navigation score $\beta$, a new neighbor $u$ is scored on its navigation codes only if
\begin{equation}\label{eq:filter}
  c(\bar Q,u)\geq\beta-m
\end{equation}
for a margin $m\geq0$ (Line~\ref{line:s-filter}), and otherwise is marked as seen and skipped.
The beam holds only navigation scores, so the filter decides which candidates are evaluated without changing their scores.
We enable the coarse filter on the large collections (LoTTE, NQ, HotpotQA, and MS MARCO).

\subsection{Precision for Long Documents and Billion-Token Collections}\label{sec:search-codes}

\myparagraph{Long documents}
On very long documents such as the 1,030-vector page images of ViDoRe (Merged), 1-bit navigation frequently misranks candidates (Table~\appref{tab:abl-nav} in Appendix~\appref{app:experiments}).
For such collections, \colpipnn pools each document's vectors more aggressively and navigates on RSQ8 codes of the pooled embeddings.

\myparagraph{Memory-bounded collections}
On billion-token collections such as MS MARCO v2, storing RSQ8 codes for every token uses prohibitive memory.
Much as PLAID lowers per-token precision on MS MARCO v2~\cite{santhanam2022plaid}, \colpipnn reranks directly on the TQ4 token codes used to build the graph (Section~\ref{sec:build-scale}), navigates on 1-bit codes of the pooled documents (the sign bits of their TQ4 codes), and builds the coarse-filter summaries from decoded TQ4 tokens.

\myparagraph{Search data}
\colpipnn builds all search structures (graph, navigation codes, coarse summaries, and rerank codes) once during indexing.
All build times and memory figures in Section~\ref{sec:experiments} include these structures, and query times include query preparation.

%% file: algo/search.tex
\begin{algorithm}[t]
\small
\Input{Graph $G$; entry vertex $s$; query $Q$; beam width $L$; rerank size $r$; margin $m$; result size $k$}
\Output{$k$ approximate nearest documents of $Q$}
$\tilde Q\gets$ pooled query; $\bar Q\gets$ 8-token query summary\;\nllabel{line:s-query}
$B\gets\{s\}$; $V\gets\emptyset$; $S\gets\{s\}$\;
\While{$B\setminus V\neq\emptyset$}{
  $p\gets\arg\max_{u\in B\setminus V}\mathrm{nav}(\tilde Q,u)$; $V\gets V\cup\{p\}$\;
  \ForEach{$u\in N_G(p)\setminus S$}{
    $S\gets S\cup\{u\}$\tcp*{filtered neighbors stay seen}
    \lIf(\tcp*[f]{filter, Eq.~\eqref{eq:filter}}){$|B|=L$ \KwSty{and} $c(\bar Q,u)<\min_{v\in B}\mathrm{nav}(\tilde Q,v)-m$}{\textbf{continue}}\nllabel{line:s-filter}
    Compute $\mathrm{nav}(\tilde Q,u)$ (Eq.~\eqref{eq:nav}); insert $u$ into $B$ (keeping top $L$)\;\nllabel{line:s-nav}
  }
}
$\mathcal R\gets$ up to $r$ candidates in $B$ with the largest navigation scores\;
\Return{the $k$ documents in $\mathcal R$ maximizing $\chamfer(Q,\cdot)$ (RSQ8)}\;\nllabel{line:s-rerank}
\caption{\small \colpipnn multi-stage search, adding coarse filtering, 1-bit navigation, and full-token reranking to Algorithm~\ref{alg:beam}.}
\label{alg:search}
\end{algorithm}

%% file: 5_experiments.tex
\section{Experimental Evaluation}\label{sec:experiments}

We compare \method with eight multi-vector retrieval systems on eleven text datasets (up to 138 million documents and 7.95 billion tokens) and one collection of document images (Section~\ref{sec:exp-comparison}).
Ablation studies then isolate where its gains come from (Section~\ref{sec:exp-ablations}).

\begin{figure*}[t]
  \centering
  \includegraphics[width=\textwidth,trim=0 0 0 27pt,clip]{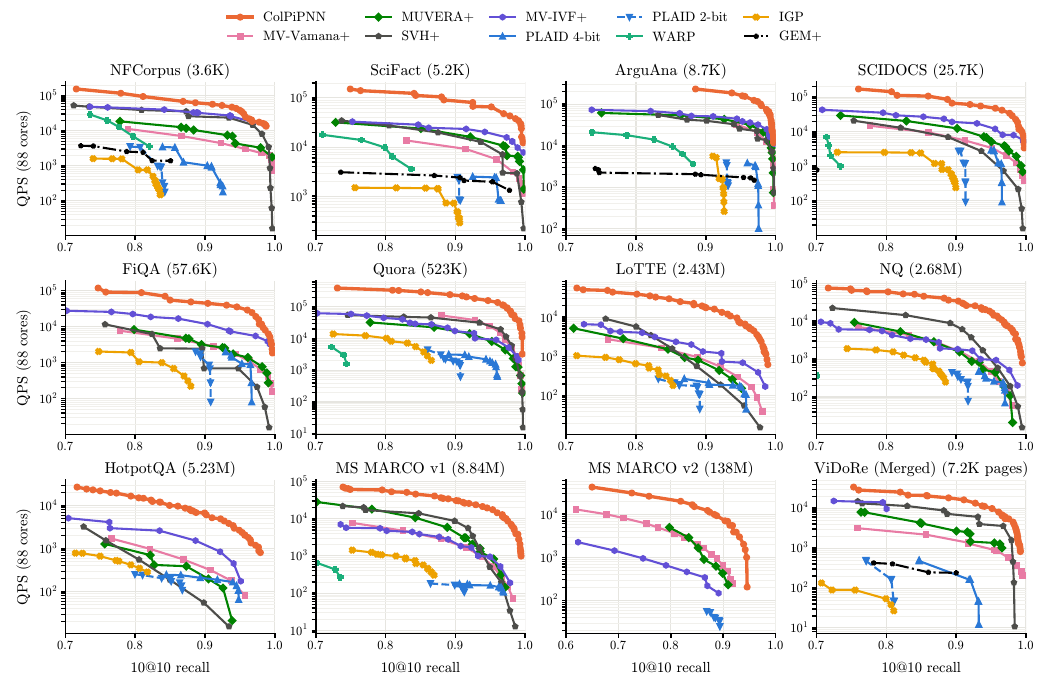}\\[0pt]
  \includegraphics[width=\textwidth,trim=0 306pt 0 0,clip]{figs/e2e_throughput.pdf}
  \caption{\small Query throughput (88 cores) versus 10@10 recall (document counts in parentheses). Curves show Pareto frontiers; omitted systems timed out or were not run (Table~\ref{tab:build-time}), except \gemp on FiQA (59\%) and Quora (31\%).}
  \label{fig:e2e-throughput}
\end{figure*}

\subsection{Experimental Setup}\label{sec:exp-setup}

\myparagraph{Machine}
We run all experiments on a dual-socket server with two 44-core Intel Xeon Platinum 8481C Sapphire Rapids processors (88 physical cores, 210\,MB L3 cache, AVX-512, and AMX) and 1.4\,TB of RAM.

\begin{table}[t]
  \centering
  \footnotesize
  \caption{\small Evaluation datasets: documents ($n$), tokens ($M$), and average tokens per document ($M/n$). Text datasets use ColBERTv2; ViDoRe (Merged) uses ColPali.}
  \label{tab:datasets}
  \resizebox{\columnwidth}{!}{%
  \begin{tabular}{@{}llrrr@{}}
    \toprule
    Dataset & Domain & $n$ & $M$ & $M/n$ \\
    \midrule
    NFCorpus    & bio-medical         & 3.6K  & 0.86M & 235.5 \\
    SciFact     & scientific claims   & 5.2K  & 1.2M  & 235.7 \\
    ArguAna     & argument retrieval  & 8.7K  & 1.2M  & 139.3 \\
    SCIDOCS     & citation prediction & 25.7K & 3.8M  & 146.4 \\
    FiQA        & financial QA        & 57.6K & 7.3M  & 126.9 \\
    Quora       & duplicate questions & 523K  & 8.1M  & 15.6  \\
    LoTTE       & forum QA            & 2.43M & 339M  & 139.7 \\
    NQ          & Wikipedia QA        & 2.68M & 228M  & 85.1  \\
    HotpotQA    & multi-hop QA        & 5.23M & 307M  & 58.6  \\
    MS MARCO v1 & web passages        & 8.84M & 597M  & 67.5  \\
    MS MARCO v2 & web passages        & 138M  & 7.95B & 57.5  \\
    \midrule
    ViDoRe (Merged) & document images  & 7.2K  & 7.4M  & 1,030 \\
    \bottomrule
  \end{tabular}
  }
  \vspace{-10pt}
\end{table}

\myparagraph{Datasets}
Table~\ref{tab:datasets} summarizes our twelve evaluation datasets.
Eight text collections come from BEIR~\cite{thakur2021beir} (NFCorpus~\cite{boteva2016}, SciFact~\cite{wadden-etal-2020-fact}, ArguAna~\cite{wachsmuth-etal-2018-retrieval}, SCIDOCS~\cite{cohan-etal-2020-specter}, FiQA~\cite{maia2018fiqa}, Quora, NQ~\cite{kwiatkowski-etal-2019-natural}, and HotpotQA~\cite{yang2018hotpotqadatasetdiverseexplainable}), alongside LoTTE~\cite{santhanam2022colbertv2} and MS MARCO v1 and v2~\cite{bajaj2018msmarcohumangenerated}.
At 7.95 billion tokens (4.07\,TB in fp32, nearly 3$\times$ our server's RAM), MS MARCO v2 stress-tests billion-token scaling.
We embed all text with ColBERTv2~\cite{santhanam2022colbertv2} (128 dimensions, 32 tokens per query).
For document images, we follow LEMUR~\cite{jaasaari2026lemur} and merge the nine English ViDoRe datasets~\cite{faysse2025colpali} into ViDoRe (Merged), where ColPali~\cite{faysse2025colpali} embeds each of the 7,158 pages into 1,030 vectors.
We compute each query's exact top-10 documents by brute force under Chamfer similarity and report 10@10 recall (Section~\ref{sec:background}).

\myparagraph{Existing Systems}
We compare against eight systems across the three main families of multi-vector retrieval.
Among token-level systems, PLAID~\cite{santhanam2022plaid} (with 2-bit and 4-bit codes) uses ColBERTv2's centroid-pruned residual index, WARP~\cite{scheerer2025warp} adds XTR-style score imputation to PLAID's 4-bit index, IGP~\cite{bian2025igp} searches the centroids with a proximity graph, and \svh~\cite{gowda2026mvivf} searches a graph over all tokens and reranks the top lifted documents.
For single-vector reductions, \muvera~\cite{dhulipala2024muvera} indexes fixed-dimensional document encodings in a proximity graph and reranks candidates under Chamfer similarity.
Among native document indexes, \mvvamana~\cite{gowda2026mvivf} builds a Vamana graph~\cite{subramanya2019diskann} under Chamfer similarity, \mvivf~\cite{gowda2026mvivf} clusters documents with multi-vector $k$-means, and GEM~\cite{tian2026gem} builds per-cluster graphs under a quantized earth mover's distance.
We omit FastPlaid~\cite{fastplaid2025}, which matched PLAID's recall on FiQA but searched 5--8$\times$ more slowly in our testing.

\myparagraph{Strengthening the Baselines}
Unmodified, PLAID, WARP, IGP, and GEM cannot index even FiQA within our 2-hour limit, and \mvvamana and \muvera time out on larger collections.
To isolate our algorithmic contribution rather than report unmodified baselines as out of time, we re-engineered every baseline without altering its retrieval algorithm or accuracy, producing strengthened baselines that exceed the unmodified state of the art.
Specifically, we replace slow CPU $k$-means and PyTorch centroid assignment with AMX-accelerated CPU $k$-means~\cite{bessa2026emeans}, compute build-time Chamfer distances with \colpipnn's int8 AMX kernel, and build single-vector graphs with GINGER's \pipnn implementation~\cite{salwasser2026ginger}.
For GEM, exact earth mover's distances and pair caching allow it to index seven datasets instead of none.
In the geometric mean, these optimizations speed up construction by over 17$\times$ across the six build entries in Table~\appref{tab:baseline-opt} (2.1$\times$ to over 260$\times$) and raise query throughput by 13$\times$ across the four search-accelerated baselines (3.0$\times$ to 87$\times$).
Appendix~\appref{app:baseline-opt} details each change and verifies that index quality is preserved.
We denote these strengthened versions by \mvvamanap, \muverap, \svhp, \mvivfp, and \gemp, and keep the names PLAID, WARP, and IGP since we only accelerate their construction $k$-means and leave their index formats and search code unchanged.

\myparagraph{Environment and Protocol}
We compile all C++ systems with Clang 21.1.8 (\texttt{-O3 -march=native}), except GINGER and GEM, which keep their own build configurations, and run PLAID, WARP, and IGP on PyTorch 2.5.1.
We build each system in increasing order of dataset size under a 2-hour limit (12 hours on MS MARCO v2).
Once a build exceeds this limit, we mark that dataset and all larger ones out of time (OOT).
We measure query throughput across all 88 physical cores (using 176 hyperthreads for \mvsic, Appendix~\appref{app:details}), and latency as the mean query time on a single pinned thread.
To trace each system's Pareto frontier of query throughput and recall, we sweep search parameters down to 10 queries per second (details in Appendix~\appref{app:details}).

\myparagraph{Index Parameters}
\method uses $R=64$, top-level fanout $f=2$, maximum leaf size $\ell=1024$, $\kappa=16$, $C=64$, $\gamma=0.2$, and $\alpha=1$ ($\alpha=0.98$ when building from TQ4 codes on MS MARCO v2).
At search time, \colpipnn navigates on 1-bit codes of documents pooled at Ward threshold 0.2 (removing 32--52\% of tokens) and reranks the top 50--300 candidates on RSQ8 codes (TQ4 on MS MARCO v2).
On the large text collections it also enables the coarse filter (Section~\ref{sec:search-filter}), and on ViDoRe (Merged) it navigates on RSQ8 codes of pooled embeddings instead (Section~\ref{sec:search-codes}).
All baselines use their recommended release parameters.
We will open-source our implementation, baseline improvements, benchmark harness, and build scripts.

\subsection{Comparison with Existing Systems}\label{sec:exp-comparison}
We compare the systems on query throughput, latency, construction time, and memory, summarizing speedups across datasets by their geometric means (Table~\ref{tab:speedups}).
Across all twelve datasets, \colpipnn \emph{answers queries faster at every recall level reached by a competitor} and \emph{builds fastest on all eleven text datasets}, while using comparable or less memory than the other graph indexes. %

\begin{table}[t]
  \centering
  \caption{\small \colpipnn speedup over the strongest competitor (I\,=\,\mvivfp, S\,=\,\svhp, V\,=\,\mvvamanap, M\,=\,\muverap) in 88-core query throughput, single-threaded latency, and build time. --: no competitor reaches 95\% single-threaded above 10\,QPS (HotpotQA) or 4-bit codes cap recall below 95\% (v2).}
  \label{tab:speedups}
  \resizebox{\columnwidth}{!}{%
  \begin{tabular}{@{}lrrrrr@{}}
    \toprule
    & \multicolumn{2}{c}{Throughput} & \multicolumn{2}{c}{Latency} & \\
    \cmidrule(lr){2-3} \cmidrule(lr){4-5}
    Dataset & 90\% & 95\% & 90\% & 95\% & Build \\
    \midrule
    NFCorpus    & 1.9$\times$ I  & 1.7$\times$ I  & 1.7$\times$ I  & 1.4$\times$ I  & 2.0$\times$ I \\
    SciFact     & 3.6$\times$ I  & 3.4$\times$ I  & 2.7$\times$ I  & 2.7$\times$ I  & 1.8$\times$ M \\
    ArguAna     & 4.2$\times$ I  & 4.0$\times$ I  & 2.4$\times$ I  & 2.7$\times$ I  & 2.3$\times$ I \\
    SCIDOCS     & 3.5$\times$ I  & 3.8$\times$ I  & 4.2$\times$ I  & 5.0$\times$ I  & 3.6$\times$ I \\
    FiQA        & 3.7$\times$ I  & 5.0$\times$ I  & 5.8$\times$ I  & 6.2$\times$ I  & 4.1$\times$ I \\
    Quora       & 5.0$\times$ V  & 6.2$\times$ S  & 3.2$\times$ V  & 4.6$\times$ V  & 1.9$\times$ I \\
    LoTTE       & 13.4$\times$ I & 10.2$\times$ I & 13.9$\times$ V & 20.4$\times$ I & 3.7$\times$ I \\
    NQ          & 4.7$\times$ S  & 18.0$\times$ I & 6.0$\times$ S  & 18.5$\times$ M & 3.3$\times$ I \\
    HotpotQA    & 5.4$\times$ I  & 13.5$\times$ I & 7.7$\times$ I  & --             & 3.1$\times$ I \\
    MS MARCO v1 & 3.7$\times$ S  & 19.6$\times$ I & 4.2$\times$ S  & 11.8$\times$ V & 2.6$\times$ M \\
    MS MARCO v2 & 11.9$\times$ V & --             & 6.3$\times$ V  & --             & 2.8$\times$ M \\
    \midrule
    ViDoRe (Merged) & 2.5$\times$ S & 2.6$\times$ S & 3.0$\times$ S & 3.2$\times$ S & 0.25$\times$ M \\
    \bottomrule
  \end{tabular}}
\end{table}

\begin{table*}[t]
\small
  \centering
  \caption{\small Index build times, including search codes (split into search codes and graph for \colpipnn), grouped by index family. Cells are shaded by slowdown relative to the fastest system in each row (green: fastest; yellow-green to red: $\le 3\times$, $3$--$10\times$, $10$--$50\times$, $>50\times$/OOT/OOM). OOT: $>2$\,h ($>12$\,h on MS MARCO v2); OOM: $>1.4$\,TB RAM; --: WARP assumes 32-token queries. PLAID, WARP, and IGP use accelerated $k$-means.}
  \label{tab:build-time}
  \begingroup
  \setlength{\aboverulesep}{0pt}%
  \setlength{\belowrulesep}{0pt}%
  \renewcommand{\arraystretch}{1.15}%
  \resizebox{\textwidth}{!}{%
  \begin{tabular}{@{}lrrrrrrrrrrrr@{}}
    \toprule
    & \multicolumn{3}{c}{\colpipnn} & \multicolumn{3}{c}{Native document} & \multicolumn{1}{c}{Red.} & \multicolumn{5}{c}{Token-level} \\
    \cmidrule(lr){2-4} \cmidrule(lr){5-7} \cmidrule(lr){8-8} \cmidrule(l){9-13}
    Dataset & Search codes & Graph & Total & \mvivfp & \mvvamanap & \gemp & \muverap & \svhp & PLAID 4-bit & PLAID 2-bit & WARP & IGP \\
    \midrule
    NFCorpus & 90ms & 375ms & \cellcolor{hmBest}\textbf{465ms} & \cellcolor{hmLow}910ms & \cellcolor{hmMid}2.8s & \cellcolor{hmSev}5m 39s & \cellcolor{hmLow}1.0s & \cellcolor{hmLow}1.2s & \cellcolor{hmHigh}6.8s & \cellcolor{hmHigh}7.1s & \cellcolor{hmHigh}6.0s & \cellcolor{hmHigh}10.6s \\
    SciFact & 220ms & 465ms & \cellcolor{hmBest}\textbf{685ms} & \cellcolor{hmLow}1.6s & \cellcolor{hmMid}3.8s & \cellcolor{hmSev}13m 28s & \cellcolor{hmLow}1.2s & \cellcolor{hmLow}1.8s & \cellcolor{hmHigh}7.9s & \cellcolor{hmHigh}10.1s & \cellcolor{hmHigh}13.0s & \cellcolor{hmHigh}14.8s \\
    ArguAna & 160ms & 295ms & \cellcolor{hmBest}\textbf{455ms} & \cellcolor{hmLow}1.0s & \cellcolor{hmMid}2.9s & \cellcolor{hmSev}6m 39s & \cellcolor{hmMid}1.4s & \cellcolor{hmMid}1.7s & \cellcolor{hmHigh}9.2s & \cellcolor{hmHigh}10.7s & \cellcolor{hmHigh}7.9s & \cellcolor{hmHigh}14.2s \\
    SCIDOCS & 100ms & 749ms & \cellcolor{hmBest}\textbf{849ms} & \cellcolor{hmMid}3.1s & \cellcolor{hmMid}6.9s & \cellcolor{hmSev}29m 57s & \cellcolor{hmMid}3.7s & \cellcolor{hmMid}4.2s & \cellcolor{hmHigh}19.1s & \cellcolor{hmHigh}23.9s & \cellcolor{hmHigh}33.3s & \cellcolor{hmHigh}30.0s \\
    FiQA & 290ms & 1.1s & \cellcolor{hmBest}\textbf{1.4s} & \cellcolor{hmMid}5.7s & \cellcolor{hmHigh}17.1s & \cellcolor{hmSev}52m 5s & \cellcolor{hmMid}7.9s & \cellcolor{hmMid}8.3s & \cellcolor{hmHigh}40.2s & \cellcolor{hmHigh}27.0s & \cellcolor{hmHigh}30.9s & \cellcolor{hmHigh}56.2s \\
    Quora & 370ms & 1.2s & \cellcolor{hmBest}\textbf{1.5s} & \cellcolor{hmLow}2.9s & \cellcolor{hmHigh}21.9s & \cellcolor{hmSev}20m 42s & \cellcolor{hmHigh}59.6s & \cellcolor{hmMid}9.5s & \cellcolor{hmHigh}29.1s & \cellcolor{hmHigh}50.0s & \cellcolor{hmHigh}53.2s & \cellcolor{hmHigh}45.6s \\
    LoTTE & 12.5s & 49.2s & \cellcolor{hmBest}\textbf{1m 2s} & \cellcolor{hmMid}3m 46s & \cellcolor{hmHigh}16m 50s & \cellcolor{hmSev}OOT & \cellcolor{hmMid}5m 43s & \cellcolor{hmMid}8m 1s & \cellcolor{hmHigh}39m 50s & \cellcolor{hmHigh}39m 3s & \cellcolor{hmHigh}42m 17s & \cellcolor{hmHigh}39m 26s \\
    NQ & 7.7s & 28.8s & \cellcolor{hmBest}\textbf{36.5s} & \cellcolor{hmMid}2m 1s & \cellcolor{hmHigh}8m 56s & \cellcolor{hmSev}OOT & \cellcolor{hmMid}5m 56s & \cellcolor{hmMid}4m 49s & \cellcolor{hmHigh}13m 19s & \cellcolor{hmHigh}20m 1s & \cellcolor{hmHigh}21m 29s & \cellcolor{hmHigh}20m 18s \\
    HotpotQA & 15.4s & 38.7s & \cellcolor{hmBest}\textbf{54.1s} & \cellcolor{hmMid}2m 48s & \cellcolor{hmHigh}11m 1s & \cellcolor{hmSev}OOT & \cellcolor{hmHigh}11m 59s & \cellcolor{hmMid}6m 27s & \cellcolor{hmHigh}26m 9s & \cellcolor{hmHigh}35m 1s & \cellcolor{hmHigh}37m 4s & \cellcolor{hmHigh}35m 34s \\
    MS MARCO v1 & 19.5s & 1m 13s & \cellcolor{hmBest}\textbf{1m 32s} & \cellcolor{hmMid}6m 53s & \cellcolor{hmHigh}22m 32s & \cellcolor{hmSev}OOT & \cellcolor{hmLow}3m 56s & \cellcolor{hmMid}14m 8s & \cellcolor{hmHigh}51m 1s & \cellcolor{hmHigh}1h 7m & \cellcolor{hmHigh}1h 9m & \cellcolor{hmHigh}1h 4m \\
    MS MARCO v2 & 1m 8s & 17m 31s & \cellcolor{hmBest}\textbf{18m 39s} & \cellcolor{hmHigh}3h 35m & \cellcolor{hmHigh}4h 32m & \cellcolor{hmSev}OOT & \cellcolor{hmLow}51m 25s & \cellcolor{hmSev}OOM & \cellcolor{hmSev}OOT & \cellcolor{hmHigh}11h 48m & \cellcolor{hmSev}OOT & \cellcolor{hmSev}OOT \\
    \midrule
    ViDoRe (Merged) & 2.8s & 3.6s & \cellcolor{hmMid}6.3s & \cellcolor{hmMid}13.0s & \cellcolor{hmHigh}1m 19s & \cellcolor{hmSev}27m 8s & \cellcolor{hmBest}\textbf{1.6s} & \cellcolor{hmMid}8.1s & \cellcolor{hmHigh}46.4s & \cellcolor{hmHigh}48.1s & -- & \cellcolor{hmSev}1m 43s \\
    \bottomrule
  \end{tabular}}%
  \endgroup
\end{table*}

\myparagraph{Query Throughput}
Figure~\ref{fig:e2e-throughput} plots query throughput against recall across all twelve datasets.
\colpipnn is the fastest system on every dataset at every recall level reached by a competitor, and its maximum recall (97.9--99.7\%, and 94.6\% on MS MARCO v2 under 4-bit codes) is higher than or within 1\% of the best baseline's.
Its geometric mean speedup over the fastest competitor is 4.5$\times$ at 90\% recall (up to 13$\times$ on LoTTE) and 6.0$\times$ at 95\% (up to 20$\times$ on MS MARCO v1).
Because different baselines are second-best on different datasets, \colpipnn's advantage over any single system is even larger.

\emph{Native document indexes (\mvivfp, \mvvamanap, \gemp).} The Chamfer-based native indexes are the strongest competitors overall (at 90\% recall, \mvivfp is second-best on seven datasets and \mvvamanap on two).
On larger collections, \colpipnn's speedup over \mvivfp and \mvvamanap widens sharply with recall as their probe counts and beam widths grow rapidly.
On ViDoRe (Merged), \colpipnn is 4.2$\times$ faster than \mvvamanap at 99\% recall, a level no other competitor reaches.

\gemp builds its graphs under a quantized earth mover's distance rather than Chamfer similarity, and its recall varies widely across datasets.
It reaches 90--98\% recall on SciFact, ArguAna, and ViDoRe (Merged), where \colpipnn is 35--111$\times$ faster at 90\% recall, but plateaus at 31--85\% on the other four datasets it indexes.

\emph{Single-vector reductions (\muverap).} \muverap avoids query-time token lifting, but approximating Chamfer closely requires high dimensionality and deep reranking.
It is never the fastest competitor on query throughput, trailing \colpipnn by 10.7$\times$ in the geometric mean at 90\% recall (4.6--30$\times$) and 13.4$\times$ at 95\% (4.6--44$\times$).

\emph{Token-level systems (PLAID, WARP, IGP, and \svhp).} Centroid-based systems trail all other families.
At 90\% recall, the fastest of PLAID, WARP, and IGP achieves 52$\times$ lower query throughput than \colpipnn in the geometric mean and 175$\times$ lower on MS MARCO v1 (228$\times$ at 87\% recall).
Centroid pruning also limits their maximum recall to 88\% (WARP), 93\% (IGP and 2-bit PLAID), or 98\% (4-bit PLAID).
The token-graph system \svhp avoids these limits and ranks second at 90\% recall on three datasets, trailing \colpipnn by 2.5$\times$ on ViDoRe (Merged).
However, it degrades sharply on longer documents and at high recall: it is 65$\times$ and 127$\times$ slower than \colpipnn on FiQA and HotpotQA.
On MS MARCO v1, it drops from 8,442 to 476 queries per second between 90\% and 95\% recall (38$\times$ lower than \colpipnn).

Section~\ref{sec:exp-ablations} shows that both \colpipnn's graph and its multi-stage search contribute to this advantage (Figure~\ref{fig:abl-search}b).

\myparagraph{Query Latency}
Single-threaded latency follows the same ordering (Table~\ref{tab:speedups}; Figure~\appref{fig:e2e-latency} in Appendix~\appref{app:experiments}), with a geometric mean speedup over the fastest competitor of 4.3$\times$ at 90\% recall and 5.4$\times$ at 95\% (up to 14$\times$ and 20$\times$ on LoTTE).
At 90\% recall, \colpipnn answers a query in 2.0\,ms on MS MARCO v1, compared with 8.4\,ms for \svhp.

\myparagraph{Index Construction}
Table~\ref{tab:build-time} reports complete construction times, splitting \colpipnn's time into search codes and graph as in GINGER~\cite{salwasser2026ginger}.
\colpipnn builds 2.6--3.7$\times$ faster than the fastest competitor on the five largest collections, 2.7$\times$ faster in the geometric mean across all text datasets, and 2.2$\times$ faster overall.
These ratios compare against our strengthened baselines to isolate \colpipnn's algorithmic contribution.

\emph{Native document indexes.} Comparing documents during construction dominates build time: against \mvvamanap, which uses the same int8 Chamfer kernels and thus isolates the construction algorithm, \colpipnn builds 10.8$\times$ faster in the geometric mean (12--16$\times$ on the seven largest text collections).
\mvivfp is the fastest native competitor (1.9--4.5$\times$ slower on text datasets smaller than MS MARCO v2), while \gemp takes 260--2,200$\times$ longer and times out from LoTTE onward.

\emph{Single-vector reductions.} \muverap builds quickly when documents are few relative to tokens, ranking second on MS MARCO v1 and v2 and building faster than \colpipnn on the 7,158-page ViDoRe (Merged) collection (1.6\,s versus 6.3\,s) because it indexes one encoding per page whereas \colpipnn partitions all 7.4 million page vectors.

\emph{Token-level systems.} Even with accelerated $k$-means, centroid-based systems spend 39--69 minutes on LoTTE and MS MARCO v1 (versus 1.0 and 1.5 minutes for \colpipnn), while \svhp builds 5--9$\times$ more slowly on the medium and large collections up to MS MARCO v1 before running out of memory on MS MARCO v2.

Against the unmodified baselines, the speedups are far larger (Table~\appref{tab:baseline-opt} in Appendix~\appref{app:baseline-opt}).
On FiQA, \colpipnn (1.4\,s) builds 50$\times$ faster in the geometric mean (7.2--135$\times$) than the four systems that finish (\mvivf, \svh, \mvvamana, and \muvera), while PLAID, WARP, IGP, and GEM exceed 2 hours.
On MS MARCO v1 (1.5 minutes for \colpipnn), six of the eight unmodified systems exceed 2 hours.

Within \colpipnn's graph build, lifting takes only 2--3\% of the time.
On FiQA, NQ, and MS MARCO v1, the token stage takes 19--22\%, scoring and pruning the shortlists 58--70\%, and int8 quantization, locality ordering, and reverse edges the remaining 8--18\%.

\begin{table}[b]
  \centering\small
  \caption{\small Index memory (GB) in RAM (components in Appendix~\appref{app:details}), grouped by index family. Ours\,=\,\colpipnn, I+\,=\,\mvivfp, V+\,=\,\mvvamanap, G+\,=\,\gemp, M+\,=\,\muverap, S+\,=\,\svhp, P4/P2\,=\,PLAID 4/2-bit, W\,=\,WARP.}
  \label{tab:memory}
  \setlength{\tabcolsep}{1.8pt}
  \resizebox{\columnwidth}{!}{%
  \begin{tabular}{@{}lrrrrrrrrrr@{}}
    \toprule
    & & \multicolumn{3}{c}{Native doc.} & \multicolumn{1}{c}{Red.} & \multicolumn{5}{c}{Token-level} \\
    \cmidrule(lr){3-5} \cmidrule(lr){6-6} \cmidrule(l){7-11}
    Dataset & Ours & I+ & V+ & G+ & M+ & S+ & P4 & P2 & W & IGP \\
    \midrule
    NFCorpus & 0.12 & 0.13 & 0.17 & 0.44 & 0.13 & 0.22 & 0.06 & 0.03 & 0.06 & 0.04 \\
    SciFact & 0.17 & 0.19 & 0.24 & 0.63 & 0.19 & 0.32 & 0.09 & 0.05 & 0.09 & 0.05 \\
    ArguAna & 0.17 & 0.19 & 0.24 & 0.63 & 0.20 & 0.32 & 0.09 & 0.05 & 0.09 & 0.05 \\
    SCIDOCS & 0.54 & 0.58 & 0.75 & 1.95 & 0.63 & 1.01 & 0.27 & 0.15 & 0.26 & 0.14 \\
    FiQA & 1.05 & 1.14 & 1.47 & 3.79 & 1.26 & 2.03 & 0.52 & 0.29 & 0.51 & 0.28 \\
    Quora & 1.23 & 1.25 & 1.69 & 4.35 & 3.80 & 2.22 & 0.59 & 0.33 & 0.57 & 0.31 \\
    LoTTE & 49.2 & 51.9 & 68.1 & -- & 57.4 & 100 & 24.1 & 13.2 & 23.2 & 12.4 \\
    NQ & 33.7 & 34.9 & 46.0 & -- & 44.1 & 64.0 & 16.2 & 8.87 & 15.6 & 8.29 \\
    HotpotQA & 45.8 & 46.8 & 61.9 & -- & 67.6 & 82.8 & 21.8 & 12.0 & 21.0 & 11.2 \\
    MS MARCO v1 & 88.4 & 91.1 & 120 & -- & 90.8 & 165 & 42.2 & 23.1 & 40.7 & 21.6 \\
    MS MARCO v2 & 672 & 690 & 540 & -- & 718 & -- & -- & 311 & -- & -- \\
    \midrule
    ViDoRe (Merged) & 1.08 & 1.15 & 1.48 & 3.81 & 1.01 & 2.04 & 0.52 & 0.28 & -- & 0.28 \\
    \bottomrule
  \end{tabular}}
\end{table}

\myparagraph{Memory}
Table~\ref{tab:memory} reports each index's memory footprint.
\colpipnn spends most of its memory on RSQ8 rerank codes (89\% of its 88\,GB on MS MARCO v1), with little overhead from the graph, pooled 1-bit codes, and coarse summaries.
Because the other non-centroid systems keep full-token rerank codes alongside bulkier navigation structures, \colpipnn uses less memory than all of them on all ten text datasets except MS MARCO v2 and matches \muverap on ViDoRe (Merged).
Against the native document indexes, it uses 2--11\% less than \mvivfp, 26--29\% less than \mvvamanap, and 3.5--3.7$\times$ less than \gemp, which reranks in fp32.
Against \muverap and \svhp, it uses 3--68\% and 45--51\% less, with the largest gap to \muverap on Quora (3.1$\times$), where documents are short.
\colpipnn's peak construction memory is also 1.5--2.5$\times$ lower than \mvivfp's on those datasets (Appendix~\appref{app:experiments}).
Centroid-based systems are more compact (roughly half the memory for 4-bit PLAID and WARP, and a quarter for 2-bit PLAID and IGP), but have one to two orders of magnitude lower query throughput.

\myparagraph{Scaling to MS MARCO v2}
MS MARCO v2 (138 million passages, 7.95 billion tokens, 4.07\,TB in fp32) stress-tests every system on a dataset whose fp32 embeddings do not fit in memory.
None of the eight unmodified baselines can index MS MARCO v2 within our memory and 12-hour time limits.
Even after our optimizations, half of them still fail: \svhp runs out of memory (a graph over 7.95 billion tokens alone would take 2.0\,TB), while WARP, IGP, \gemp, and 4-bit PLAID exceed the 12-hour build limit.
Building from TQ4 token codes, \colpipnn finishes in just 18.6 minutes, compared with 51 minutes for \muverap (2.8$\times$), 3.6 hours for \mvivfp (12$\times$), and 4.5 hours for \mvvamanap (15$\times$).
Only one centroid system finishes with accelerated $k$-means: 2-bit PLAID (11.8 hours, 38$\times$).

At query time, \colpipnn reaches 94.6\% recall, whereas \mvvamanap, \muverap, and \mvivfp plateau at 92\%, 91\%, and 89\% on the same TQ4 rerank codes.
At 90\% recall, \colpipnn serves 7,500 queries per second on 88 cores (7.3\,ms single-threaded latency), 12$\times$ faster than \mvvamanap (46\,ms) and 19$\times$ faster than \muverap.
At 87\% recall, near 2-bit PLAID's 89\% maximum, \colpipnn serves 12,200 queries per second, 9$\times$ faster than \mvvamanap, 56$\times$ faster than \mvivfp, and 223$\times$ faster than 2-bit PLAID.
Taken together, \colpipnn brings nearly eight-billion-token multi-vector retrieval to a single CPU server, combining a sub-20-minute build with 7.3\,ms latency at 90\% recall.

\subsection{Ablation Studies}\label{sec:exp-ablations}
\begin{figure}[t]
  \centering
  \includegraphics[width=\columnwidth]{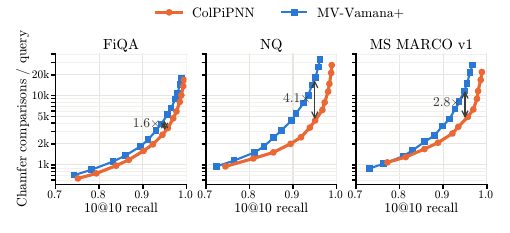}
  \caption{\small Graph quality: Chamfer comparisons/query vs.\ 10@10 recall under standard RSQ8 beam search (arrows: 95\% recall).}
  \label{fig:abl-graph}
\end{figure}

\begin{figure}[t]
  \centering
  \includegraphics[width=\columnwidth]{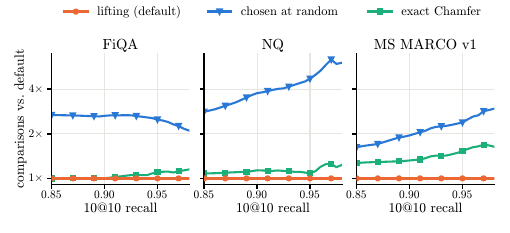}
  \caption{\small Exact fp32 beam-search comparisons vs.\ default lifting when selecting $C=64$ candidates at random or by exact Chamfer.}
  \label{fig:abl-nolift}
\end{figure}

We now examine the design choices behind \colpipnn's construction and search.
Our ablations are performed on FiQA, NQ, and MS MARCO v1 unless noted otherwise.
We measure graph quality as the Chamfer comparisons per query standard full-token beam search (Algorithm~\ref{alg:beam}) needs for a given recall (RSQ8 in Figure~\ref{fig:abl-graph}, exact fp32 in Figure~\ref{fig:abl-nolift} and Appendix~\appref{app:experiments}, without navigation codes, query compression, or the coarse filter).
This measure isolates the graph from the search implementation and the hardware.

\myparagraph{Graph Quality}
Lifting replaces incremental insertion's beam searches with an estimate from partial token evidence, yet produces better graphs.
Under the same standard beam search, \colpipnn needs 1.6$\times$, 4.1$\times$, and 2.8$\times$ fewer comparisons than \mvvamanap at 95\% recall on FiQA, NQ, and MS MARCO v1 (Figure~\ref{fig:abl-graph}) while reaching higher maximum recall (98.9--99.4\% versus 96.2--98.9\%).
Both graphs have similar average degree (19--27) and cost per expanded document, yet \mvvamanap requires beam widths up to 1,024 at 95\% recall versus 256--384 for \colpipnn.
Although the two graphs link a similar share of each document's exact 10-NNs, incremental insertion starts every search from one entry vertex and concentrates incoming edges on hubs: \mvvamanap's entry vertex receives 48,364 and 83,336 incoming edges on NQ and MS MARCO v1, whereas no document in \colpipnn receives more than 137.

\begin{figure}[t]
  \centering
  \includegraphics[width=\columnwidth]{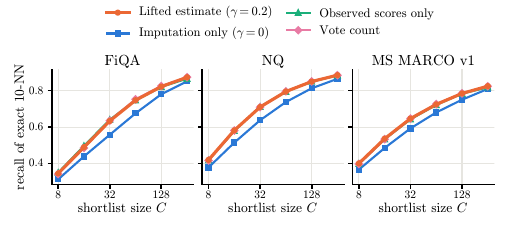}
  \caption{\small Recall of exact Chamfer 10-NN among the top-$C$ lifted candidates for four ranking rules (2,000 sampled documents).}
  \label{fig:abl-estimator}
\end{figure}

\myparagraph{Lifted Shortlist Quality}
On 2,000 sampled documents per dataset, we measure how many exact Chamfer 10-NNs appear in the top-$C$ shortlist under four rankings of the same candidates (Figure~\ref{fig:abl-estimator}): our estimate in Equation~\eqref{eq:lift} ($\gamma=0.2$), pure score imputation ($\gamma=0$, as in \xtr), the sum of observed scores, and the vote count $c_A(B)$.
At $C=64$, the default shortlist captures 75\%, 79\%, and 72\% of exact 10-NNs on FiQA, NQ, and MS MARCO v1 before pruning keeps roughly 20 neighbors per document.
Pure imputation ($\gamma=0$) loses 4--8 percentage points for $C \in [16, 64]$.
The other three rankings agree within 0.8 percentage points of recall, and graphs built from vote counts stay within $-7\%$ to $+4\%$ of the default graph's comparisons on FiQA and NQ.
This agreement occurs because overlapping leaves act like locality-sensitive hash buckets: tokens sharing a leaf are already close, so observed scores $v_a(B)$ exceed $\tau_a$ by only 0.025--0.034 on average compared with the $\gamma=0.2$ missing-token penalty.
Once $\gamma$ dominates that spread, lifting ranks primarily by vote count ($\gamma\to\infty$) and is insensitive to $\gamma$.

\myparagraph{Lifting vs.\ Random and Exact Shortlists}
From the same candidate pool of 676--1,128 documents on average, we compare lifting's 64-candidate shortlist against random and exact-Chamfer selection (Figure~\ref{fig:abl-nolift}).
Random selection needs 2.0--6.0$\times$ more comparisons at 90--98\% recall and lowers maximum recall, confirming that ranking matters.
Scoring the entire pool by exact Chamfer similarity computes 11--18$\times$ more Chamfer scores and slows builds by 7.1--7.6$\times$, yet produces graphs that need up to 15\% more comparisons on FiQA, 8--23\% more on NQ, and 32--64\% more on MS MARCO v1.
Although exact shortlists link more true 100-NNs (72--73\% of edges versus 53--58\% for lifting), their neighbors are less diverse and incoming edges are less evenly spread, leaving more documents with at most two incoming edges (33,708 versus 18,291 on MS MARCO v1) and a higher 99th-percentile in-degree (49--51 versus 41--44).
Random selection spreads in-degrees evenly but links few near neighbors (6\% of edges reach exact 10-NNs versus 23--25\% for lifting).
Lifting achieves both near-neighbor recall and balanced in-degrees while adding only 2--3\% to build time.

\myparagraph{Other Construction Choices}
Appendix~\appref{app:experiments} evaluates three additional construction choices.
Top-level fanout $f=2$ is necessary and sufficient: $f=1$ needs up to 1.7$\times$ more comparisons at 98\% recall on MS MARCO v1, while higher fanout adds no consistent gain.
Building on token-pooled documents hurts graph quality, cutting build time by 26--59\% but needing up to 2$\times$ more comparisons at 98\% recall on MS MARCO v1, so \colpipnn pools only for navigation.
Building from TQ4 codes yields essentially identical graphs across the entire recall range on FiQA, NQ, and MS MARCO v1, matching the query throughput and maximum recall (within 0.13 percentage points) of int8-built graphs.
TQ4 construction is also 1.2--1.4$\times$ faster on NQ and MS MARCO v1 and cuts MS MARCO v1 peak memory from 476\,GB to 133\,GB.

\begin{figure}[t]
  \centering
  \includegraphics[width=\columnwidth]{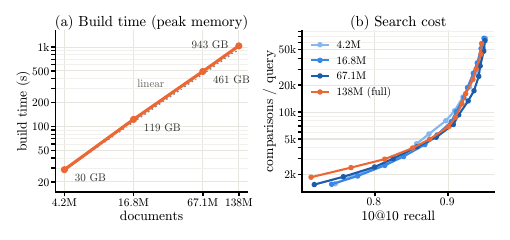}
  \caption{\small Scaling on nested MS MARCO v2 subsets (4-bit): (a) build time and peak memory; (b) comparisons/query vs.\ 10@10 recall.}
  \label{fig:abl-scale}
\end{figure}

\myparagraph{Scaling with Collection Size}
To isolate collection size from data distribution, we build \colpipnn from the same TQ4 codes (with four token shards on every size) on nested MS MARCO v2 subsets of 4.2M, 16.8M, 67.1M, and 138M documents (Figure~\ref{fig:abl-scale}).
Construction scales linearly across all four sizes, with peak memory growing 31$\times$ and build time 36$\times$ over this 33$\times$ increase (3.9$\times$ memory and 4.0--4.3$\times$ time per 4$\times$ step).
In contrast, search cost barely grows across this 33$\times$ increase: comparisons per query rise from 2,359 to 2,793 at 80\% recall and decrease from 8,571 (4.2M) to 6,805 (138M) at 90\% recall, as denser neighborhoods trigger more pruning (at fixed $\alpha=0.98$) and lower average out-degree from 28.1 to 25.7.
Construction also scales well across cores, running 60$\times$ faster on 88 threads than on a single thread on NQ (Appendix~\appref{app:experiments}).

\begin{figure}[t]
  \centering
  \includegraphics[width=\columnwidth]{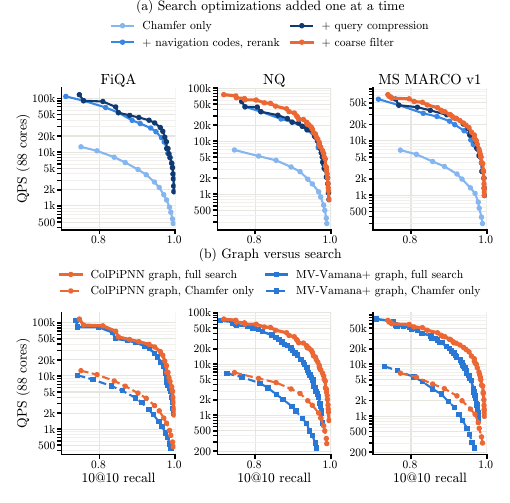}
  \caption{\small Search ablations (int8 graphs). (a) Cumulative Pareto frontiers adding optimizations to RSQ8 search (``Chamfer only''; coarse filter on NQ, MS MARCO v1). (b) \colpipnn vs.\ \mvvamanap graphs under Chamfer-only (dashed) and full search (solid).}
  \label{fig:abl-search}
  \vspace{-10pt}
\end{figure}

\myparagraph{Search Optimizations}
Starting from standard beam search that scores each candidate with Chamfer similarity on RSQ8 codes of all its tokens, we add the optimizations of Section~\ref{sec:implementation} one at a time (Figure~\ref{fig:abl-search}a).
Navigating on 1-bit codes of pooled documents and reranking the top 100 or 300 candidates accounts for most of the gain, speeding up search by 6.4--9.3$\times$ between 80\% and 95\% recall without lowering maximum recall (99.4--99.6\% compared with 98.9--99.4\%).
Query compression adds up to 1.4$\times$, and the coarse filter adds 1.3--1.5$\times$ on NQ and MS MARCO v1 at 80\% recall and 1.1--1.5$\times$ at 90\% (less at higher recall, where more neighbors pass it).
Together, these optimizations make search 9--13$\times$ faster at 90--95\% recall.
The best navigation precision depends on document length: on the text datasets, 1-bit codes are 2.5--4.3$\times$ faster than RSQ8 codes of pooled documents, whereas on ViDoRe (Merged), RSQ8 codes of pooled embeddings are 4.4$\times$ faster (Table~\appref{tab:abl-nav} in Appendix~\appref{app:experiments}).

\myparagraph{Graph vs.\ Search Contributions}
To separate the contributions of the graph and the search, we evaluate both \colpipnn's and \mvvamanap's graphs using \colpipnn's search implementation, with and without the optimizations (Figure~\ref{fig:abl-search}b).
The search optimizations speed up both graphs by 7--15$\times$ between 80\% and 97\% recall, and on \mvvamanap's graph they run 8.5--16$\times$ faster than \mvsic's own search.
\colpipnn's graph contributes a second factor that grows with collection size and recall, from 1.1--1.6$\times$ on FiQA to 1.2--4.6$\times$ on NQ and MS MARCO v1, and the two gains multiply.
On NQ at 95\% recall, \colpipnn's search raises \mvvamanap from 470 to 5,200 queries per second (11$\times$), and its graph raises it to 17,400 (3.4$\times$), a 37$\times$ gain.

\begin{figure}[t]
  \centering
  \includegraphics[width=\columnwidth]{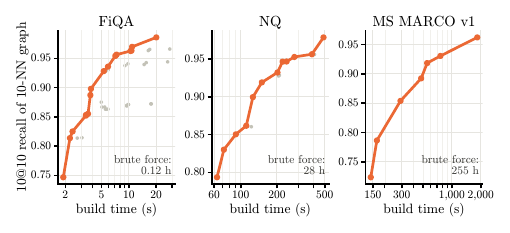}
  \caption{\small Directed Chamfer 10-NN graphs: 10@10 recall (2,000 docs) vs.\ build time sweeping fanout, repetitions, $\kappa$, $C$ (curves: Pareto frontiers; brute force from 2,000-doc AMX runs).}
  \label{fig:abl-knn}
\end{figure}

\myparagraph{Chamfer $k$-NN Graph Construction}
Beyond ANNS indexes, build-time lifting constructs accurate directed Chamfer $k$-NN graphs orders of magnitude faster than brute force (Figure~\ref{fig:abl-knn}; parameter sweep details in Appendix~\appref{app:experiments}).
Keeping the top-10 scored shortlist candidates reaches 98.6\% 10-NN recall in 20 seconds on FiQA, 98\% in 8 minutes on NQ (200$\times$ faster than brute force), and 92\% in 9 minutes or 96\% in 31 minutes on MS MARCO v1 (500$\times$ faster than an estimated 255 hours for brute force).

\subsection{Summary of Findings}\label{sec:exp-summary}

\begin{enumerate}[leftmargin=*]
  \item \textbf{\colpipnn achieves the fastest build and query times, even against strengthened baselines.}
  On all twelve datasets, \colpipnn delivers the highest query throughput (4.5$\times$ over the strongest competitor at 90\% recall and 6.0$\times$ at 95\% in the geometric mean, up to 20$\times$ on MS MARCO v1) and lowest latency (4.3$\times$ and 5.4$\times$) at every recall level reached by a competitor.
  It builds fastest on all eleven text datasets (2.7$\times$ on average, 2.2$\times$ overall, trailing only \muverap on ViDoRe).
  \item \textbf{Centroid-based systems trail native document and graph indexes by an order of magnitude or more.}
  Token-level IVF systems (PLAID, WARP, and IGP) achieve 52$\times$ lower query throughput than \colpipnn in the geometric mean at 90\% recall (175$\times$ lower on MS MARCO v1), build 33--45$\times$ more slowly on MS MARCO v1 even with accelerated $k$-means, and limit maximum recall to 88--98\%.
  The closest competitors are our strengthened document-level and graph baselines (\mvivfp, \svhp, \mvvamanap, and \muverap).
  \item \textbf{Build-time lifting outperforms incremental insertion and exact candidate selection.}
  Without document-level search during construction, \colpipnn builds 10.8$\times$ faster than \mvvamanap using the same Chamfer kernels while needing 1.6--4.1$\times$ fewer comparisons at 95\% recall.
  Exact Chamfer selection slows builds by 7.1--7.6$\times$ and yields less navigable graphs.
  \item \textbf{Graph navigation tolerates 1-bit pooled codes, and graph and search gains multiply.}
  On text datasets, 1-bit pooled navigation with query compression, coarse filtering, and reranking speeds up search by 7--15$\times$ on both \colpipnn and \mvvamanap graphs without reducing maximum recall (pooled RSQ8 is fastest on ViDoRe).
  On NQ at 95\% recall, our search (11$\times$) and graph (3.4$\times$) compound to 37$\times$ higher query throughput than \mvvamanap.
  \item \textbf{Native multi-vector graph retrieval scales to billions of tokens on one machine.}
  Construction scales linearly in both time and memory while search cost barely grows over a 33$\times$ corpus increase.
  On MS MARCO v2 (138M passages, 7.95B tokens), \colpipnn builds in 18.6 minutes and serves 7,500 queries per second at 90\% recall (7.3\,ms latency), whereas no unmodified baseline can index it within our memory and 12-hour limits, and half still fail even after our optimizations.
\end{enumerate}

%% file: 6_related.tex
\section{Related Work}\label{sec:related}

\myparagraph{Token-level systems and score imputation}
Most multi-vector systems retrieve tokens and lift them to documents on every query.
PLAID~\cite{santhanam2022plaid} (ColBERTv2's index~\cite{santhanam2022colbertv2}) prunes documents via token centroids before decompressing residuals, WARP~\cite{scheerer2025warp} adds \xtr-style score imputation~\cite{lee2023xtr}, and IGP~\cite{bian2025igp} searches the centroids with a proximity graph.
Other token-level indexes add bit-vector prefiltering or hierarchical clustering~\cite{nardini2024emvb,martinico2026tachiom}, hash tokens~\cite{engels2023dessert,li2025biovss}, or target GPUs~\cite{bian2026gigp,mo2026vecflowchamfer}.
\svh~\cite{gowda2026mvivf} builds one proximity graph over all tokens and searches it for each query token, so both index size and search work scale with the total token count.
These token-level systems all perform lifting at query time, and centroid pruning in PLAID, WARP, and IGP limits maximum recall to 88--98\% (Section~\ref{sec:exp-comparison}).
\colpipnn instead lifts once at build time via Equation~\eqref{eq:lift} and searches a document-level graph.

\myparagraph{Reductions to single-vector search}
\muvera~\cite{dhulipala2024muvera} maps documents and queries to fixed-dimensional vectors, searches a single-vector index, and reranks under Chamfer similarity, requiring thousands of dimensions and deep reranking for high recall. LEMUR~\cite{jaasaari2026lemur} instead trains a corpus-specific neural projection.

\myparagraph{Native multi-vector indexes}
\mvvamana and \mvivf~\cite{gowda2026mvivf} index documents directly under Chamfer similarity using a Vamana graph or multi-vector $k$-means, while GEM~\cite{tian2026gem} builds per-cluster graphs under a quantized earth mover's distance.
These native indexes avoid query-time lifting but compare documents throughout construction via insertion beam searches (\mvvamana and GEM) or multi-vector clustering (\mvivf).
For example, GEM's authors report 28 hours to index MS MARCO v1 on 160 threads~\cite{tian2026gem}. In our benchmark, unmodified GEM times out even on NFCorpus, and our strengthened \gemp reaches only 31--85\% exact Chamfer recall on four of the seven datasets it indexes (Section~\ref{sec:exp-comparison}).
By contrast, \colpipnn restricts comparisons to each document's lifted shortlist.

\myparagraph{Single-vector graphs, quantization, and pooling}
Single-vector proximity graphs are built by incremental insertion~\cite{malkov2020hnsw,subramanya2019diskann} or from approximate $k$-NN graphs and hierarchical clusterings~\cite{fu2019nsg,munoz2019hcnng,parlayann}.
\pipnn~\cite{rubel2026pipnn} avoids incremental search by partitioning points into overlapping leaves and computing within-leaf edges with dense matrix multiplication, and GINGER~\cite{salwasser2026ginger} adds quantized search and graph compression.
\colpipnn extends partition-based construction to multi-vector documents by partitioning tokens and lifting within-leaf matches.
As in compressed-code single-vector search~\cite{jegou2011pq,andre:hal-01239055,andre2017accelerated,gao2024rabitq,zandieh2025turboquant}, \colpipnn combines rotation-based scalar quantization at three precisions with Ward token pooling~\cite{ward1963hierarchical,clavie2024pooling} for navigation only, since constructing the graph on pooled documents degrades graph quality (Appendix~\appref{app:experiments}).

%% file: 7_conclusion.tex
\section{Conclusion}\label{sec:conclusion}

We introduced \colpipnn, showing that native proximity graphs for multi-vector retrieval can be both fast to build and fast to search even at billion-token scale.
Rather than lifting token matches on every query or searching a partial graph during construction, \colpipnn partitions all tokens into overlapping leaves and lifts within-leaf matches once at build time using a coverage-penalized estimate.
This construction produces more navigable graphs than incremental insertion or exact Chamfer candidate selection. Furthermore, replacing pruning with top-$k$ selection per-document enables the same pipeline to build accurate Chamfer $k$-NN graphs 200--500$\times$ faster than brute force.
At query time, navigating on 1-bit codes of pooled documents with a coarse summary filter restricts high-precision Chamfer scoring to the final rerank.

Across twelve datasets, even against eight baselines re-engineered for over 17$\times$ faster builds and 13$\times$ faster queries on average across the strengthened methods, \colpipnn still builds 2.2$\times$ faster overall and achieves 4.5$\times$ higher geometric mean query throughput at 90\% recall and 6.0$\times$ at 95\% (up to 20$\times$ on MS MARCO v1, where six unmodified baselines exceed our 2-hour build limit).
On the massive 7.95-billion-token MS MARCO v2 corpus, \colpipnn builds in 18.6 minutes on one server and serves 7,500 queries per second at 90\% recall, establishing native proximity graphs as a scalable foundation for multi-vector retrieval.

%% file: appendix.tex
\section{Baseline Optimizations}\label{app:baseline-opt}
Section~\ref{sec:exp-setup} summarizes our baseline optimizations.
Table~\ref{tab:baseline-opt} compares the build time and query throughput of each released implementation and our strengthened version on a representative dataset. In the geometric mean, these optimizations speed up index construction by over 17$\times$ across the six build entries and raise query throughput by 13$\times$ across the four search-accelerated baselines.
None of these changes alters a system's retrieval algorithm, its parameters, or its search results beyond run-to-run noise.

\begin{table*}[t]
  \centering
  \small
  \caption{Effect of our optimizations on the baselines, on one dataset each. Build: each system's own build timer; for \mvsic systems, this excludes the load-time quantization included in Table~\ref{tab:build-time}. QPS: query throughput with all threads at the given beam width, or at the highest recall for \gemp. OOT: out of time (2 hours).}
  \label{tab:baseline-opt}
  \begin{tabular}{llllrrr}
    \toprule
    System & Change & Dataset & Metric & Released & Ours & Speedup \\
    \midrule
    PLAID (2-bit) & CPU $k$-means, AMX nearest-centroid assignment & FiQA & build & OOT & 27.0\,s & $>$260$\times$ \\
    \mvvamanap & int8 AMX Chamfer kernel for construction & FiQA & build & 181\,s & 16.7\,s & 10.9$\times$ \\
    \mvivfp & int8 AMX Chamfer kernel for multi-vector $k$-means & FiQA & build & 10.1\,s & 4.8\,s & 2.1$\times$ \\
    \muverap & \pipnn graph over the encodings & FiQA & build & 189\,s & 7.8\,s & 24$\times$ \\
    \svhp & \pipnn graph over the tokens & FiQA & build & 68.4\,s & 8.0\,s & 8.5$\times$ \\
    \gemp & exact, cached earth mover's distance; thread safety & NFCorpus & build & OOT & 339\,s & $>$21$\times$ \\
    \midrule
    \mvvamanap & one visited table per thread in beam search & FiQA, $L=8192$ & QPS & 52.5 & 159 & 3.0$\times$ \\
    \muverap & one visited table per thread in beam search & FiQA, $L=8192$ & QPS & 68.8 & 667 & 9.7$\times$ \\
    \svhp & one visited table per thread in beam search & FiQA, $L=4096$ & QPS & 4.7 & 58.4 & 12.4$\times$ \\
    \gemp & one query per worker instead of each query on all threads & NFCorpus & QPS & 15.9 & 1,391 & 87$\times$ \\
    \bottomrule
  \end{tabular}
\end{table*}

\myparagraph{Centroid-Based Systems}
PLAID, WARP, IGP, and GEM train their token centroids with FAISS $k$-means and assign every token to its nearest centroid with PyTorch, both intended for a GPU.
We train the centroids on the CPU with e-means~\cite{bessa2026emeans}, a $k$-means variant that converges in fewer epochs. Our AMX kernel computes all nearest-centroid assignments, both within e-means and for the final codes, about 40$\times$ faster than PyTorch on the CPU. The index format and the search code are unchanged.
On our CPU-only machine, FAISS takes 640 seconds per $k$-means iteration to train PLAID's 32,768 centroids for FiQA, so $k$-means alone would take 3.6 hours. With our changes, PLAID builds its entire 2-bit index in 27 seconds.
WARP and IGP use the same two steps and, with our changes, build FiQA in 30.9 and 56.2 seconds.
The resulting indexes are as accurate as the original ones, with an nDCG@10 for PLAID and WARP on FiQA within 0.4 points of the values reported by Scheerer et al.~\cite{scheerer2025warp}.

\myparagraph{\mvvamanap and \mvivfp}
Both build with \mvsic's code and compute every Chamfer distance during construction with the int8 AMX kernel of \colpipnn instead of \mvsic's fp32 code.
\mvvamanap builds 7--11$\times$ faster than \mvvamana, and its graphs are equivalent to the original ones (Chamfer comparisons within 2\% on FiQA). It indexes MS MARCO v1 in 22.5 minutes, whereas the original implementation exceeds the time limit.
\mvivfp builds 2.1--3.1$\times$ faster than \mvivf on FiQA and NQ and reaches the same query throughput, with a maximum 10@10 recall of 0.994 compared with 0.992 on FiQA.

\myparagraph{\muverap and \svhp}
Both replace \mvsic's Vamana construction with \pipnn from the GINGER library~\cite{salwasser2026ginger}, over the fixed-dimensional encodings (\muverap) or over all tokens (\svhp), and search the resulting graphs with \mvsic's code, unchanged.
\mvsic's \muvera builds a Vamana graph over the encodings and exceeds the time limit on NQ. \muverap builds 24--62$\times$ faster on FiQA and Quora, searches at least as fast, and indexes all twelve datasets, including MS MARCO v1 in 4 minutes and MS MARCO v2 in 51 minutes.
\svh builds a Vamana graph over all tokens, which takes 42 minutes for the 228 million tokens of NQ. \svhp builds 4.7--8.9$\times$ faster on the seven BEIR datasets up to NQ and, on FiQA, reaches the same query throughput and a maximum 10@10 recall of 0.986 compared with 0.985.

\myparagraph{MS MARCO v2}
The fp32 tokens of MS MARCO v2 do not fit in memory, so \mvvamanap, \muverap, and \mvivfp build from the same TQ4 codes as \colpipnn. \svhp runs out of memory, since the edges of its graph over 7.95 billion tokens alone would take 2.0\,TB.
\mvvamanap still computes Chamfer distances with the int8 AMX kernel and searches its graph with \colpipnn's TQ4 search code. \muverap computes its encodings from the decoded tokens, stores them in int8, indexes them with \pipnn, and reranks the candidates of GINGER's search on the TQ4 codes with \colpipnn's AMX Chamfer kernel.

\myparagraph{Graph Search}
The beam search that \mvsic's graph indexes share allocated a visited table of about $L^2$ bytes for each query, so query throughput collapsed at large beam widths when all threads searched.
We reuse one table per thread, which leaves the search results unchanged and raises, for example, the query throughput of \muverap on FiQA at $L=8192$ from 68.8 to 667 queries per second.

\myparagraph{\gemp}
GEM's released construction inserts each document into the graphs of its clusters with HNSW's insertion procedure, comparing documents by the quantized earth mover's distance (qEMD), a transport problem over their cluster codes solved by network simplex.
Profiling shows that 91\% of its build time is spent in HNSW's neighbor-selection heuristic.
Whenever a new edge overflows a neighbor's list of 48 edges, the released code recomputes the qEMD between all pairs of the neighbor's candidates, up to about 1,100 transport problems, while holding the neighbor's lock, leaving only about 20 of 176 threads busy.
We make three changes that leave GEM's algorithm and parameters unchanged.
First, we solve each transport problem over the documents' distinct cluster codes with summed masses, which has the same optimum and is six times smaller on NFCorpus. We also remove the solver's limit of 1,000 iterations, which stopped it before the optimum on NFCorpus's long documents and made the distance depend on the order of its arguments. Where the released solver converges, as on MS MARCO, the distances are identical.
Second, we cache qEMD per pair of documents, which is exact because the distance is now deterministic and symmetric. On a 50,000-passage sample of MS MARCO, caching reduces the transport problems solved per insertion from about 20,000 to about 215.
Third, we add locks to two hash maps that all construction threads modified concurrently, which crashed the faster construction.
With these changes, \gemp indexes NFCorpus in 5.6 minutes (down from over 2 hours) and finishes all six text datasets up to Quora plus ViDoRe (Merged) within the time limit, timing out from LoTTE onward.
To check that they leave the index's quality unchanged, we build both versions from the same preprocessed sample of 50,000 Quora documents, which are short enough for the released construction to finish within our time limit.
The released builder takes 104 minutes versus 83 seconds for \gemp, and both indexes reach the same 10@10 recall (within 0.004 at every search setting, peaking at 0.662 and 0.663).
For query throughput, we run 88 single-threaded workers over the queries, as for PLAID and WARP, instead of GEM's parallel search of each query on all threads. This change required making one per-query buffer thread-local and leaves the search results unchanged.

\section{Experimental Details}\label{app:details}

\myparagraph{Datasets}
Following standard practice in multi-vector retrieval benchmarks~\cite{gowda2026mvivf}, we evaluate on all queries for smaller query sets (NFCorpus: 323, SciFact: 300, FiQA: 648) and a fixed random sample of 1,000 queries when the split is larger; 1,000 queries yields stable recall and latency estimates while keeping exact brute-force ground-truth computation (up to 138 million documents) and full parameter sweeps tractable.
For MS MARCO v2, whose 7.95 billion token embeddings occupy 4.07\,TB in fp32, we encode the corpus with our own AMX implementation of the ColBERTv2 encoder. Its embeddings have a cosine similarity of at least 0.99999 to those of the reference implementation.

\myparagraph{Environment and Threads}
GINGER, which builds the graphs of \muverap and \svhp, is compiled with its own configuration (GCC 15.2, \texttt{-O2 -march=native}), and \gemp keeps GEM's flags (\texttt{-Ofast -march=native}). PLAID, WARP, and IGP run on Python 3.11.
Every system builds with its default thread configuration, which is 88 threads for PLAID and WARP and all 176 hyperthreads for \mvsic, \gemp, and \colpipnn.
For query throughput, PLAID, WARP, and \gemp run 88 single-threaded workers over a shared index, IGP and \colpipnn use 88 threads, and \mvsic searches the queries in parallel on all 176 hyperthreads.

\myparagraph{Systems on Each Dataset}
\mvvamanap and \mvivfp are built with \colpipnn's int8 AMX Chamfer kernel, and \muverap's encodings and \svhp's tokens are indexed with \pipnn. All four are searched with \mvsic's code, except on MS MARCO v2, where \mvvamanap uses \colpipnn's TQ4 search, \muverap uses GINGER's search with a Chamfer rerank on the same TQ4 codes, \mvivfp reranks on TQ4 codes, and \svhp runs out of memory.
On ViDoRe (Merged), \colpipnn navigates on RSQ8 codes of pooled embeddings, and WARP is not run, since its implementation assumes 32-vector queries.

\myparagraph{Build Times}
We detail what each system's build time includes.
For \colpipnn, Table~\ref{tab:build-time} reports the construction of the quantized search data (RSQ8 rerank codes, pooled documents with their 1-bit navigation codes, and the coarse filter's summaries) and of the graph separately. On ViDoRe (Merged), its search data are RSQ8 codes of all vectors and of the pooled embeddings.
\colpipnn, \mvvamanap, and \mvivfp use int8 AMX Chamfer kernels, and on MS MARCO v2, \colpipnn, \mvvamanap, \muverap, and \mvivfp build from shared pre-quantized TQ4 token codes (encoded from the 4.07\,TB fp32 embeddings in a one-time, disk-bound pass of about 1 hour, whereas 2-bit PLAID quantizes from raw embeddings during its timed build).
For \mvvamanap, \muverap, and \svhp, build times include the TQ4 navigation and RSQ8 rerank codes that \mvsic constructs at load time. For \mvivfp, they include its RSQ8 rerank codes and load-time 1-bit codes (on MS MARCO v2, its 1-bit leaf codes and TQ4 center codes).
\gemp's times include GEM's preprocessing: token clustering, cluster codes, and the assignment of documents to clusters.

\myparagraph{Index Memory}
We detail each system's RAM footprint below.
\colpipnn keeps its graph, the 1-bit navigation codes of the pooled documents, the coarse filter's summaries (LoTTE, NQ, HotpotQA, and MS MARCO), and RSQ8 rerank codes of all tokens (TQ4 on MS MARCO v2). On ViDoRe (Merged), Table~\ref{tab:memory} reports the index navigating on RSQ8 codes of embeddings pooled at threshold 1.0 (the Pareto-optimal setting at 90--95\% recall), while Figures~\ref{fig:e2e-throughput} and~\ref{fig:e2e-latency} sweep thresholds 0.3--1.0.
\mvvamanap and \muverap keep a graph, TQ4 navigation codes, and RSQ8 rerank codes. On MS MARCO v2, both rerank on the TQ4 token codes, on which \mvvamanap also navigates directly without separate navigation structures (explaining its smaller 540\,GB footprint versus \colpipnn's 672\,GB in Table~\ref{tab:memory}).
\svhp keeps a graph over all tokens, a token-to-document map, and TQ4 navigation and RSQ8 rerank codes of all tokens.
\mvivfp keeps its $k$-means tree, TQ4 codes of its cluster centers, 1-bit leaf codes of all tokens, and RSQ8 rerank codes of all tokens (TQ4 token codes on MS MARCO v2); storing 1-bit codes for every token while \colpipnn pools documents first explains why \mvivfp uses 2--12\% more memory than \colpipnn (91.1 versus 88.4\,GB on MS MARCO v1, with 12.4 versus 9.6\,GB in navigation structures alongside 78.8\,GB of rerank codes).
PLAID, WARP, and IGP keep centroids, codes, and residuals, and \gemp keeps its graph, fp32 token vectors for its exact Chamfer rerank, and each token's cluster code.

\myparagraph{ViDoRe (Merged) Protocol}
A pass over the 1,000 queries of ViDoRe (Merged) takes only milliseconds, so each configuration runs for at least 1 second instead of 10.
Beam widths and PLAID's candidate counts stop at the first value that reaches the number of pages, and a \mvsic sweep also stops once its recall has not improved for three consecutive settings.

\myparagraph{Parameters}
Table~\ref{tab:params} lists the construction parameters and the search sweeps of every system.
For GEM, $M$, the construction beam width, and the query-side cluster filter are the defaults of the released code, while the number of clusters per document and the cluster counts follow the \mvsic suite.

\begin{table*}[t]
  \centering
  \small
  \caption{Construction parameters and search sweeps. RSQ8, TQ4: the 8-bit and 4-bit codes of Section~\ref{sec:background}. $r$: number of reranked documents. $^a$Also $r=10{,}000$ on Quora, NQ, and HotpotQA.}
  \label{tab:params}
  \begin{tabular}{@{}l>{\raggedright\arraybackslash}p{0.43\textwidth}>{\raggedright\arraybackslash}p{0.43\textwidth}@{}}
    \toprule
    System & Construction & Search sweep \\
    \midrule
    \colpipnn & $R=64$; top-level fanout $f=2$; leaves of at most $\ell=1{,}024$ tokens; leaders sampled at 2\% (at most 1,024 at the root and 512 below); $\kappa=16$; $C=64$; $\gamma=0.2$; $\alpha=1$. MS MARCO v2: from TQ4 codes, $\alpha=0.98$. & $L$ 16--8,192; $r\in\{50,100,300\}$; navigation on 1-bit codes of documents pooled at Ward threshold 0.2; optional query compression (Ward 0.2); coarse filter with 16-token summaries, 8-token query summaries, and margin 0.06 on LoTTE, NQ, HotpotQA, and MS MARCO. ViDoRe (Merged): RSQ8 navigation on embeddings pooled at thresholds $\{0.3,0.5,0.7,1.0\}$ with $r\in\{30,50,100\}$ (1-bit navigation also evaluated in Table~\ref{tab:abl-nav}). MS MARCO v2: TQ4 rerank codes (with 1-bit pooled navigation and coarse filter), $r\in\{100,300\}$. \\
    \mvvamanap & $R=64$, $L=128$, $\alpha=1$. MS MARCO v2: from TQ4 codes. & $L$ 16--8,192; TQ4 navigation, RSQ8 rerank of $\{20,50\}$. MS MARCO v2: TQ4 only, $L$ 10--4,096. \\
    \muverap & Encodings of 10,240 dimensions (2,560 on MS MARCO); \pipnn graph from GINGER with maximum degree 64, fanout $(10,3)$, two passes, $\alpha=1$. & $L$ 16--16,384; TQ4 navigation on the encodings; RSQ8 rerank (TQ4 on MS MARCO v2) of $r\in\{500,1000,5000\}^a$. \\
    \svhp & \pipnn graph over all tokens from GINGER, configured as for \muverap. & Per-token $L$ 16--8,192; RSQ8 rerank of $r\in\{50,100\}$ on the five smallest datasets and ViDoRe (Merged), $\{50,100,500\}$ on the others. \\
    \mvivfp & Multi-vector $k$-means tree with 5 int8 Lloyd iterations per level; leaves of 100 documents on the five smallest datasets and ViDoRe (Merged), 500 on the others. & Probes 1--16,384 (1--1,024 on ViDoRe (Merged)) on 1-bit codes with query compression (Ward 0.5); RSQ8 rerank (TQ4 on MS MARCO v2) of 20--500 documents. \\
    PLAID & 2 and 4 bits per dimension; $2^{\lfloor\log_2(16\sqrt{M})\rfloor}$ centroids; CPU $k$-means, 5 epochs. & Probed cells $\{1,2,4,8\}$ $\times$ candidate documents $\{256, 1{,}024, 4{,}096, 16{,}384\}$, with centroid-score thresholds 0.5--0.4. \\
    WARP & 4 bits per dimension; centroids as for PLAID. & $n_{\text{probe}}\in\{4,8,\ldots,128\}$; WARP's default $t'$ and bound 128. \\
    IGP & 2 bits per dimension; centroids as for PLAID. & $n_{\text{probe}}$ 1--32 $\times$ probed candidates 100--1,000. \\
    \gemp & $M=24$; construction beam width 80; 4 clusters per document; 1,024--8,192 fine and 64--128 coarse token clusters. & Beam width 100--4,000; rerank $\{256,512,1024\}$; query-side filter of 4 clusters per token. \\
    \bottomrule
  \end{tabular}
\end{table*}

\section{Additional Experiments}\label{app:experiments}

\begin{figure*}[!t]
  \centering
  \includegraphics[width=\textwidth,trim=0 0 0 27pt,clip]{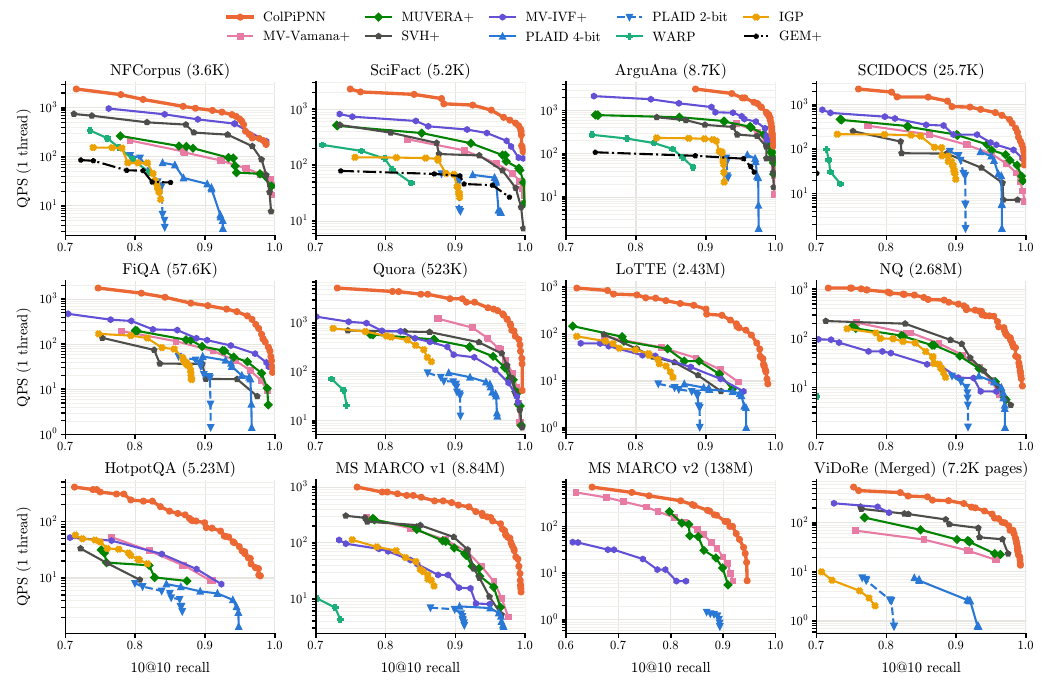}\\[0pt]
  \includegraphics[width=\textwidth,trim=0 306pt 0 0,clip]{figs/e2e_latency.pdf}
  \caption{Single-threaded query throughput (1,000 divided by the mean latency in milliseconds) versus 10@10 recall on all twelve datasets, with each query run on one thread pinned to a physical core. Each curve is the Pareto frontier of a system's parameter sweep.}
  \label{fig:e2e-latency}
\end{figure*}

\myparagraph{Query Latency}
Figure~\ref{fig:e2e-latency} shows single-threaded query throughput versus recall on all twelve datasets, and Section~\ref{sec:exp-comparison} summarizes the speedups.

\begin{figure}[!htbp]
  \centering
  \includegraphics[width=\columnwidth]{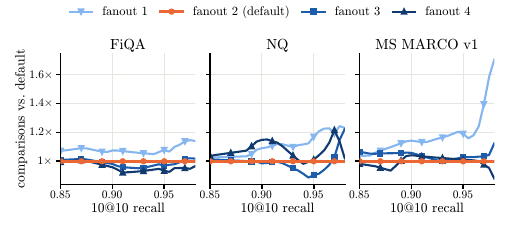}
  \caption{Chamfer comparisons per query under exact fp32 beam search, relative to the default graph (fanout 2), when each token is assigned to 1--4 leaders at the top level of the partitioning.}
  \label{fig:abl-fanout}
\end{figure}

\myparagraph{Partition Overlap}
\pipnn assigns each point to several leaders so that close points share at least one leaf.
Because a document has many tokens that can share leaves, \colpipnn assigns each token to its two closest leaders at the top level and one leader below.
Figure~\ref{fig:abl-fanout} varies this top-level fanout from 1 to 4.
Without overlap, the graphs need 8--19\% more comparisons than the default at 95\% recall and 14--70\% more at 98\%.
The gap grows with collection size and target recall, reaching 1.7$\times$ the comparisons of the default graph at 98\% recall on MS MARCO v1.
Beyond two leaders, more overlap does not improve the graph.
Fanouts 3 and 4 fluctuate around the default without a consistent trend (on NQ, fanout 3 needs 10\% fewer comparisons at 95\% recall but 22\% more at 98\%) while increasing build time by 9--19\% on NQ and MS MARCO v1.
Two top-level leaders are therefore necessary and sufficient: with many tokens per document, a second leader mainly rescues tokens near partition boundaries, which matter most for hard neighbors at high recall.

\begin{figure}[!htbp]
  \centering
  \includegraphics[width=\columnwidth]{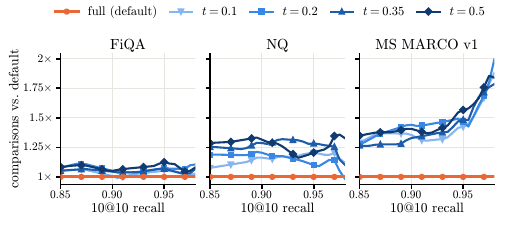}
  \caption{Chamfer comparisons per query under exact fp32 beam search for graphs built on token-pooled documents (Ward pooling with threshold $t$), relative to the default graph built on full documents.}
  \label{fig:abl-docinput}
\end{figure}

\myparagraph{Building on Token-Pooled Documents}
Pooling similar tokens within each document with Ward's method~\cite{ward1963hierarchical} shortens documents considerably, and \colpipnn already navigates on pooled documents at query time.
Building the graph on pooled documents can also reduce construction work, since every build stage scales with token count.
We pool with thresholds $t\in\{0.1,0.2,0.35,0.5\}$, which keep 66--69\% of the tokens at $t=0.1$ and 34--35\% at $t=0.5$ on NQ and MS MARCO v1, and build the graph on the pooled documents while searches in Figure~\ref{fig:abl-docinput} use exact fp32 Chamfer beam search on the full documents.
Pooling shortens the graph build by 26--59\% on NQ and 26--52\% on MS MARCO v1 (excluding pooling time), but Figure~\ref{fig:abl-docinput} shows that it degrades graph quality, especially on larger collections.
On FiQA, the graphs built on pooled documents need at most 13\% more comparisons than the default, and on NQ 10--28\% more at 95\% recall.
On MS MARCO v1, they need 42--57\% more at 95\% recall and 1.8--2.0$\times$ as many at 98\%.
On MS MARCO v2, a graph built on documents pooled at $t=0.2$ needs 2.2$\times$ the comparisons of the full-document graph at 90\% recall under the same TQ4 search.

On MS MARCO v1, even the mildest threshold ($t=0.1$, merging only near-duplicate tokens) degrades graph quality almost as much as $t=0.5$.
Because Ward pooling replaces merged tokens with unweighted re-normalized centroids, repeated terms lose multiplicity in the Chamfer sum, which likely distorts the document-to-document scores used during pruning.
\colpipnn therefore builds its graph on full documents and uses pooled documents only for navigation codes at search time, where reranking on all tokens corrects their errors.

\begin{figure}[!htbp]
  \centering
  \includegraphics[width=\columnwidth]{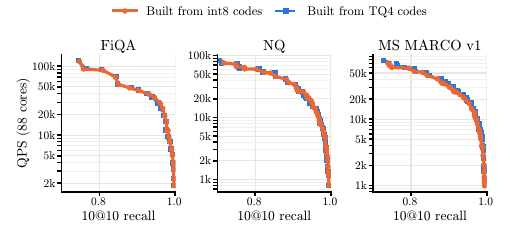}
  \caption{Query throughput (88 cores) versus 10@10 recall of graphs built from int8 codes (the default) and from TQ4 codes (as on MS MARCO v2), both searched with the same 1-bit navigation and RSQ8 rerank codes.}
  \label{fig:abl-p4build}
\end{figure}

\myparagraph{Building from TQ4 Codes}
Building from TQ4 codes yields essentially identical graphs to int8 builds while using far less memory and running faster on large collections.
On MS MARCO v2, \colpipnn builds its graph from TQ4 codes of the tokens, decoding them to int8 for every Chamfer computation, including pruning (Section~\ref{sec:build-scale}).
To test whether these coarser codes degrade graph quality, we also build graphs from TQ4 codes on FiQA, NQ, and MS MARCO v1 with the same parameters and search both graphs using the same 1-bit navigation and RSQ8 rerank codes.
As Figure~\ref{fig:abl-p4build} shows, the query-throughput--recall curves coincide across the entire recall range: average degrees differ by at most 0.04, maximum recalls differ by at most 0.13 percentage points, and geometric mean query throughput is 0.98--1.08$\times$ that of the int8-built graphs.
On NQ and MS MARCO v1, building from TQ4 codes is also 1.2$\times$ and 1.4$\times$ faster including encoding (while FiQA builds in 1.1--1.3 seconds either way), because the document stage reads half as many bytes per candidate (31.9 instead of 50.6 seconds on MS MARCO v1).
Because the build never loads fp32 tokens, peak build memory on MS MARCO v1 drops from 476\,GB to 133\,GB (3.6$\times$ lower).

\begin{table}[!htbp]
  \centering
  \caption{Peak memory (GB) of building \colpipnn and \mvivfp on the eleven text datasets, including the fp32 tokens read before construction (or the TQ4 codes on MS MARCO v2).}
  \label{tab:mvivf-buildmem}
  \small
  \begin{tabular}{@{}lrrrr@{}}
    \toprule
    Dataset & Input & \colpipnn & \mvivfp & Ratio \\
    \midrule
    NFCorpus & 0.44 & \textbf{1.28} & 1.97 & 1.5$\times$ \\
    SciFact & 0.63 & \textbf{1.54} & 2.68 & 1.7$\times$ \\
    ArguAna & 0.62 & \textbf{1.48} & 2.67 & 1.8$\times$ \\
    SCIDOCS & 1.92 & \textbf{3.74} & 8.91 & 2.4$\times$ \\
    FiQA & 3.75 & \textbf{6.77} & 16.3 & 2.4$\times$ \\
    Quora & 4.17 & \textbf{9.77} & 15.5 & 1.6$\times$ \\
    LoTTE & 173.8 & \textbf{269.8} & 681.5 & 2.5$\times$ \\
    NQ & 116.9 & \textbf{182.7} & 414.5 & 2.3$\times$ \\
    HotpotQA & 157.0 & \textbf{245.3} & 513.9 & 2.1$\times$ \\
    MS MARCO v1 & 305.6 & \textbf{475.5} & 981.3 & 2.1$\times$ \\
    MS MARCO v2 & 525.7 & \textbf{943.6} & 1,063.0 & 1.1$\times$ \\
    \bottomrule
  \end{tabular}
\end{table}

\myparagraph{Build Memory}
Table~\ref{tab:mvivf-buildmem} compares the peak memory of building \colpipnn and \mvivfp, measured as the maximum resident set size including the input fp32 tokens (or TQ4 codes on MS MARCO v2).
\mvivfp uses 2.1--2.5$\times$ as much peak memory as \colpipnn on the four largest datasets below MS MARCO v2 and 1.5--2.4$\times$ on the six smaller ones.
On MS MARCO v1, \mvivfp peaks at 981\,GB (70\% of our server's memory, or 3.2$\times$ the fp32 tokens), whereas \colpipnn peaks at 476\,GB (1.6$\times$ the fp32 tokens, holding mainly the input tokens, their int8 codes, and its token lists).
Building from TQ4 codes lowers \colpipnn's peak on MS MARCO v1 further, to 133\,GB.
On MS MARCO v2, where both systems build from the same TQ4 codes, \mvivfp peaks at 1,063\,GB and \colpipnn at 944\,GB.

\begin{figure}[!htbp]
  \centering
  \includegraphics[width=\columnwidth]{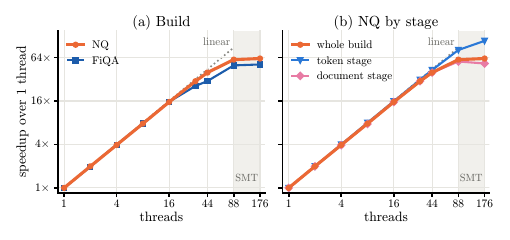}
  \caption{Parallel scaling of \colpipnn's construction: speedup over a single thread, with the build restricted to the first $t$ cores (one socket up to 44 threads; shaded: hyperthreading). (a) Whole build on FiQA and NQ. (b) The token and document stages on NQ.}
  \label{fig:abl-threads}
\end{figure}

\myparagraph{Parallel Scaling}
Figure~\ref{fig:abl-threads} shows how construction scales with the number of threads on FiQA and NQ. The graphs are identical at every thread count.
On NQ, the build scales almost linearly within one socket, by 15.5$\times$ on 16 threads and 39.6$\times$ on all 44 cores of the socket.
On both sockets, it reaches 60$\times$ on 88 threads, which reduces the graph build from 29 minutes to 29.5 seconds, and hyperthreading (176 threads, the default in Table~\ref{tab:build-time}) saves a further 4\% (to 28.5 seconds).
FiQA, which builds in 1.1 seconds on 88 threads, scales by 50$\times$.
Figure~\ref{fig:abl-threads}b separates the stages on NQ.
The token stage (partitioning and leaf GEMMs) scales by 81$\times$ on 88 threads and 109$\times$ with hyperthreading.
The document stage scales linearly within one socket, but the second socket speeds it up by only 1.4$\times$, to 56$\times$ overall.
The bottleneck is scoring each shortlist with full-token Chamfer similarity, which first reads the 64 candidates' tokens from across the collection.
Its total CPU time doubles from 44 to 88 threads, while pruning (which reads the same tokens again) grows by 12\% and the token stage by at most 3\%.
Hyperthreading does not help the document stage, whose Chamfer computations run on AMX units that the two hyperthreads of a core share.

\myparagraph{Chamfer $k$-NN Graphs}
Applications such as clustering and near-duplicate detection need exact Chamfer $k$-NN graphs rather than navigable ANNS graphs.
Build-time lifting supports this directly: instead of pruning the shortlist, we score it with full-token Chamfer similarity and keep each document's top 10 candidates as a directed 10-NN graph.
We measure the recall of these graphs for 2,000 sampled documents and sweep the parameters that control how much evidence lifting collects: the fanout ($f\in\{2,4,10\}$ at the top level or two-level fanouts $\{(4,2),(8,2),(8,4),(10,2)\}$), the number of independent repetitions of the partitioning ($1$ or $2$, merging all repetitions' leaf matches into each token's single top-$\kappa$ list $L_a$ before lifting), the length $\kappa\in\{16,32,64\}$ of each token's candidate list, and the shortlist size $C\in\{64,128,256,512\}$.

Figure~\ref{fig:abl-knn} shows that lifting produces accurate 10-NN graphs orders of magnitude faster than brute force.
With the default parameters, the recall equals that of the shortlist (72--79\%), since the shortlist bounds what the exact scoring can find.
Raising $\kappa$ and $C$ lifts this bound, after which additional fanout and repetitions pay off.
On MS MARCO v1, for example, \colpipnn reaches 92\% recall in 9 minutes and 96\% in 31 minutes, whereas brute force would take an estimated 255 hours (500$\times$ longer).
On NQ, it reaches 98\% recall in 8 minutes (200$\times$ faster than brute force), and on FiQA 98.6\% in 20 seconds.
Unlike single-vector \pipnn~\cite{rubel2026pipnn}, which gains recall mainly from higher fanout and repetitions, multi-vector $k$-NN construction also needs larger $\kappa$ and $C$ so true neighbors appear in enough token lists to enter the shortlist.

\begin{table*}[!htbp]
  \centering
  \small
  \caption{Navigation codes. Query throughput (88 cores) at 90\% and 95\% 10@10 recall when \colpipnn navigates on 1-bit (default), 4-bit (TQ4), or 8-bit (RSQ8) codes of the pooled documents and reranks on 8-bit codes of all tokens, plus the maximum recall and index memory (relative to the default) when it ranks on 8-bit codes of the pooled documents alone. Best settings over pooling thresholds 0.1--1.0 and rerank depths 30--300 (without the coarse filter on text). --: did not reach 95\% recall; $\times$: not evaluated.}
  \label{tab:abl-nav}
  \begin{tabular}{@{}lrrrrrrrr@{}}
    \toprule
    & \multicolumn{2}{c}{1-bit + rerank} & \multicolumn{2}{c}{4-bit + rerank} & \multicolumn{2}{c}{8-bit + rerank} & \multicolumn{2}{c}{8-bit only} \\
    \cmidrule(lr){2-3} \cmidrule(lr){4-5} \cmidrule(lr){6-7} \cmidrule(lr){8-9}
    Dataset & 90\% & 95\% & 90\% & 95\% & 90\% & 95\% & max.\ recall & memory \\
    \midrule
    FiQA & \textbf{44,859} & \textbf{32,106} & 15,062 & 7,402 & 14,899 & 7,390 & 0.929 & 64\% \\
    NQ & \textbf{29,043} & \textbf{17,804} & 8,551 & 4,048 & 11,631 & 5,036 & 0.942 & 64\% \\
    HotpotQA & \textbf{5,273} & \textbf{1,644} & 1,924 & 739 & 2,028 & 665 & 0.930 & 61\% \\
    LoTTE & \textbf{17,471} & \textbf{6,765} & 4,455 & 1,442 & 4,441 & 1,585 & 0.922 & 61\% \\
    MS MARCO v1 & \textbf{26,964} & \textbf{15,134} & 8,445 & 3,952 & 8,193 & 3,904 & 0.916 & 61\% \\
    \midrule
    ViDoRe (Merged) & 3,922 & -- & 16,636 & 9,556 & \textbf{17,200} & \textbf{9,997} & $\times$ & $\times$ \\
    \bottomrule
  \end{tabular}
\end{table*}

\myparagraph{Navigation Code Precision}
\colpipnn navigates on 1-bit codes of pooled documents and reranks on 8-bit (RSQ8) codes of all tokens.
Table~\ref{tab:abl-nav} compares 1-bit, 4-bit (TQ4), and 8-bit (RSQ8) navigation codes and tests whether the rerank is needed.
On the text datasets, 1-bit navigation is the fastest across both recall targets, outperforming 4-bit and 8-bit navigation by 2.5--3.9$\times$ at 90\% recall and 2.2--4.7$\times$ at 95\% (2.5--4.3$\times$ against 8-bit with reranking).
With 59--140 tokens per document, 1-bit codes rank pooled documents well enough for a short rerank to recover the exact order while occupying only 16 bytes per token before panel padding, versus 132 bytes for 8-bit codes (8.25$\times$ larger).

4-bit navigation ranks pooled documents as accurately as 8-bit navigation: at matched pooling threshold, rerank depth, and beam width, both reach nearly identical recall with the same number of Chamfer comparisons (e.g., on NQ at threshold 0.5 and $L=256$, 95.0\% versus 94.8\% recall with 4,322 versus 4,334 comparisons per query).
Halving the precision does not speed up navigation, however.
To use the CPU's int8 dot-product instructions, the 4-bit navigation scorer stores each pooled code unpacked at one byte per dimension, reading as many bytes per token as 8-bit navigation and performing the same arithmetic.
Without the coarse filter, 4-bit navigation stays within 11\% of 8-bit navigation on five datasets and is 20--26\% slower on NQ.
Placing 4-bit navigation behind the coarse filter (which 8-bit navigation does not support) speeds it up by 1.2--1.6$\times$ over unfiltered 8-bit navigation at 95\% recall on HotpotQA, LoTTE, and MS MARCO v1 because the filter skips distant candidates, yet it remains 1.5--4.3$\times$ slower than unfiltered 1-bit navigation across the text datasets.

On ViDoRe (Merged), where each page has 1,030 vectors, the trade-off reverses: 1-bit navigation misranks pages so often that recall stays below 91\% even with large beams, whereas 8-bit navigation on embeddings pooled at threshold 1.0 is 4.4$\times$ faster at 90\% recall and reaches 99\%.
4-bit navigation matches 8-bit within 4\% at 90--95\% recall and also reaches 99\%, so either precision avoids the misranking of 1-bit codes on long pages.
Finally, ranking on 8-bit codes of the pooled documents alone, without the full-token rerank codes, would shrink the index by 36--39\% on the text datasets, but recall then plateaus at 92--94\%, so the rerank codes are necessary.